%% file: main.tex
\documentclass[sigconf, nonacm]{acmart}

\usepackage{pvldb}% VLDB/PVLDB formatting overrides, see pvldb.sty for details.
\renewcommand\vldbdoi{XX.XX/XXX.XX}
\renewcommand\vldbpages{XXX-XXX}
\renewcommand\vldbavailabilityurl{https://github.com/mitdbg/RAPTOR} 
\usepackage[normalem]{ulem}
\usepackage{enumitem}
\usepackage{hyperref}
\usepackage{colortbl}
\usepackage{multirow}
\usepackage{pgfplots}
\usepackage{algorithm}
\usepackage{amsmath}
\usepackage[noend]{algpseudocode}
\usepackage{xcolor}
\newcommand{\joy}[1]{\textcolor{black}{#1}}
\pgfplotsset{compat=1.18}
\definecolor{oneshot}{HTML}{EB6834}
\definecolor{oneshotdark}{HTML}{8F3510}
\definecolor{randomgray}{HTML}{A6A6A6}
\definecolor{randomdark}{HTML}{3D3D3D}
\tikzset{every picture/.style={/utils/exec={\sffamily}}}

\definecolor{lightgreen}{RGB}{235,248,235}

\makeatletter
\newcount\vldb@authbxcount
\let\vldb@orig@typeset@author@bx\@typeset@author@bx
\def\@typeset@author@bx{%
  \vldb@orig@typeset@author@bx
  \global\advance\vldb@authbxcount\@ne
  \ifnum\vldb@authbxcount=2 \unskip\linebreak\fi}
\makeatother

\begin{document}
\title{Agent-Driven Optimization for Semantic Query Plans}
% if shorter: RAPTOR: Agent-Driven Optimizer for Semantic Query Plans

%%
%% The "author" command and its associated commands are used to define the authors and their affiliations.
\author{Joy Ren}
\affiliation{
  \institution{MIT}
  \country{}
}
\email{joyren@mit.edu}

\author{Matthew Russo}
\affiliation{
  \institution{MIT}
  \country{}
}
\email{mdrusso@csail.mit.edu}

\author{Michael Cafarella}
\affiliation{
  \institution{MIT}
  \country{}
}
\email{michjc@csail.mit.edu}

\author{Tim Kraska}
\affiliation{
  \institution{MIT}
  \country{}
}
\email{kraska@mit.edu}

\author{Samuel Madden}
\affiliation{
    \institution{MIT}
    \country{}
}
\email{madden@csail.mit.edu}

\input{sections/abstract}

\maketitle

\vldbtopmatter
\input{sections/introduction}
\input{sections/overview}

\input{sections/algorithms}
\input{sections/evaluation}
\input{sections/related-work}
\input{sections/conclusion}
\bibliographystyle{ACM-Reference-Format}
\bibliography{references}
\end{document}

%% file: sections/abstract.tex
\begin{abstract}
Semantic query processing engines use LLM-powered maps, filters, joins, and aggregates to query large unstructured datasets. These engines execute trees of LLM-powered and relational operators called \textit{semantic query plans}. Optimizing these plans is difficult due to the combinatorial nature of the plan search space and the complex performance trade-offs between optimizations. Current optimizers for these plans are ineffective and inefficient: they often fail to find the best-performing plans and have large optimization overheads. To address these limitations, we present RAPTOR: an agent-driven query optimizer that efficiently finds high-performing plans by iteratively exploring the dataset and plan performance, writing semantic query plans, and learning optimization trade-offs. Unlike existing optimizers that use predefined algorithms to apply one optimization at a time, our agent-driven framework fully leverages frontier LLMs' strong reasoning capabilities to make several high-potential query rewrites and accelerate the search process. Furthermore, RAPTOR supports a broader space of operator- and plan-level optimizations and is equipped with finer-grained metrics to better understand complex interactions between operators. We evaluated RAPTOR on workloads with varying domains, query tasks, and query complexity against baselines and MOAR, a state-of-the-art optimizer. RAPTOR's plans achieved higher quality than any plan on MOAR's frontier in $28\%$ of queries with an average $1.12\times$ quality improvement. Compared to MOAR plans with a similar quality, RAPTOR averaged $4.85\times$ lower cost. RAPTOR achieved these gains while also searching very efficiently. Averaged across searches, $58\%$ of RAPTOR's explored plans improved the cost-quality Pareto frontier (only $23\%$ of MOAR's did) and RAPTOR incurred $6.05\times$ and $2.89\times$ lower optimization cost and latency. 
\end{abstract}

%% file: sections/introduction.tex
\section{Introduction}
\begin{figure*}[!t]
    \centering
    \includegraphics[width=17.5cm]{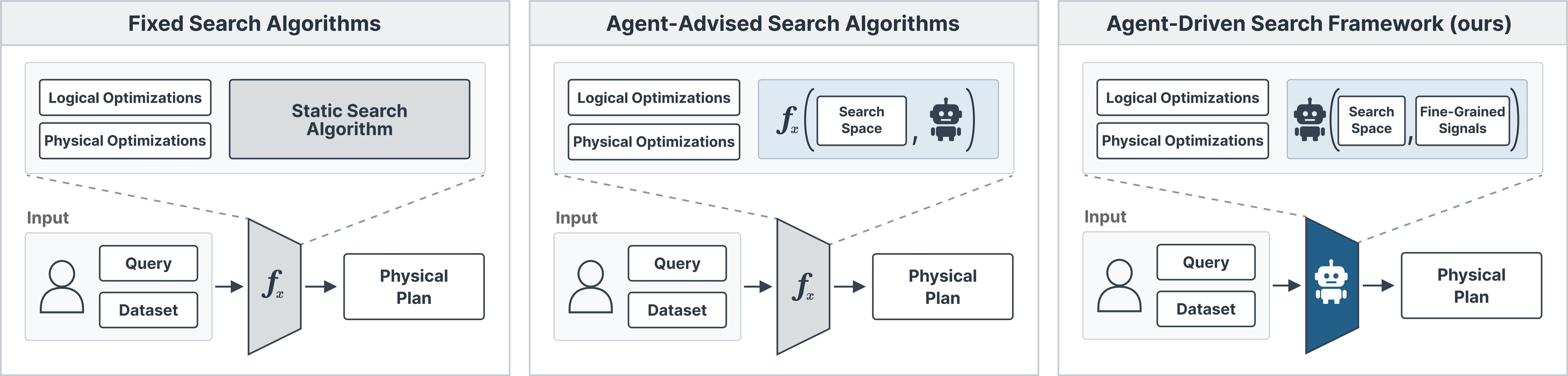}
    \caption{Comparison of optimization frameworks. Optimizers apply logical and physical optimizations to produce the best plan for a user's query and dataset. (Left) A fully algorithmic optimizer uses a fixed sampling algorithm to explore optimizations. (Center) An algorithm guides the optimization search and an agent helps select and write optimizations. (Right) An ``agent-driven" optimizer uses an agent, equipped with fine-grained signals, to fully guide and write the optimizations.}
    \label{fig:optimizer-taxonomy}
\end{figure*}
In both industry and academia, LLMs have been used to perform data processing tasks including information extraction, question answering, and summarization over large collections of unstructured data. To accomplish such tasks, semantic query processing engines execute \textit{semantic query plans}, sequences of LLM-powered operators such as maps, filters, and aggregations \cite{liu2025palimpzest, patel2025lotus, shankar2024docetl, liskowski2025cortex, he2025bigquery, jo2024thalamus}. A single task can be implemented through thousands of distinct semantic query plans, each with varying logical implementations (i.e., operator composition) and physical implementations (e.g., operator model, model prompt) \cite{russo2025abacus, wei2026moar, sanmartino2026stretto}. Each plan achieves a different performance trade-off in terms of quality, cost, and latency, with some plans experiencing more performance variance than others. In multi-operator plans, pairs of operators may interact in unpredictable ways to improve or degrade the overall plan performance. Finally, plan performance may vary depending on the input task and dataset.

\joy{Due to these complexities, optimization is needed to find plans with strong performance trade-offs and improve over naive plans (e.g., ones with a simple logical structure and the same model per operator), which are often suboptimal \cite{wei2026moar}}. Thus, semantic query plan optimization is a challenging multi-objective optimization problem over a combinatorially large search space \cite{russo2025abacus} where the effects of operator choices are complex and dataset- and task-dependent.

% Thus, semantic query plan optimization is a challenging multi-objective optimization problem over a combinatorially large search space \cite{russo2025abacus} where the effects of operator choices on optimization objectives are complex. Furthermore, semantic query plan performance can vary significantly depending on the input task and dataset, so optimization must be robust across different data and task contexts.

\textbf{Limitations of Prior Work.} Due to the unpredictable nature of LLM inference, existing optimizers for semantic query processing use sampling to estimate the performance of different plans \cite{russo2025abacus, wei2026moar, patel2025lotus, sanmartino2026stretto, liskowski2026streaming, sun2025quest, zeighami2025bargain, shankar2026task}. This turns optimization into a search problem, in which a fixed sample budget is used to find and tune optimizations that work well for a given query and dataset. In practice, these optimizers often have high optimization overheads and fail to find good plans (ones with high quality, low cost, low latency, and low variance) \joy{\cite{wei2026moar, russo2025abacus}}. There are two fundamental reasons why they suffer from these issues. First, an optimizer's space of potential plans (its \textit{search space}) may not contain plans that perform well for a given task and dataset. Second, even if good plans exist in its search space, the optimizer may search inefficiently and fail to find a good plan before exhausting its search budget.

To illustrate how these problems manifest in prior work, we present a high-level taxonomy of optimizers for semantic query plans in Figure~\ref{fig:optimizer-taxonomy}. We refer to the first category of algorithms as ``Fixed Search Algorithms" (left column, Figure~\ref{fig:optimizer-taxonomy}). These optimizers are equipped with a set of logical and physical optimizations and apply an algorithm, which is fixed at runtime, to search for the best implementation of a semantic query plan given these optimizations. Frameworks like LOTUS \cite{patel2025lotus} and BARGAIN \cite{zeighami2025bargain} implement semantic filters and maps with model cascades that are cheaper than invoking a frontier model on every input \cite{patel2025lotus, zeighami2025bargain, liskowski2026streaming, shankar2026task}. These frameworks primarily suffer from having a restricted search space (e.g., \joy{a fixed hierarchy of models}) that may not be useful for (or even applicable to) many queries. Other frameworks like Abacus \cite{russo2025abacus} admit a broader set of optimizations and rely on a predefined search algorithm (e.g., a multi-armed bandit) to search for optimizations that work well for a given query. While these optimizers have less restricted search spaces, the static nature of their algorithms makes their search inefficient. For example, if a strong model performs poorly on a semantic map, a human might deduce that small models are likely to perform worse and skip them, whereas a multi-armed bandit will continue to waste its search budget on these models.

More recent optimizers, which we call "Agent-Advised Search Algorithms" (center column, Figure~\ref{fig:optimizer-taxonomy}), have tried to address these issues by placing a reasoning agent within the optimizer's search algorithm to propose and write optimizations \cite{wei2026moar, shankar2024docetl, nirvana2026zhu}. The agent-advised plan writing is more efficient than sampling-based optimization selection in prior work \cite{russo2025abacus, cadenza2026ha}. For example, when a strong model performs poorly on a semantic map, the agent may rewrite the prompt instead of changing the model. However, these methods still rely on predefined search algorithms and heuristics, such as MCTS and UCT for MOAR \cite{wei2026moar}, to decide \textit{which} plan in its search space it should apply a rewrite directive to. When this heuristic is inaccurate, optimization cost is wasted on improving low-potential plans. Furthermore, MOAR prunes its search space (e.g., by removing models performing poorly in an initial sweep) to help the agent navigate the large space, \joy{but often removes optimal plans}. While improving upon prior work, these optimizers still rely on heuristic-driven algorithms to drive the optimization search, thus inhibiting their search efficiency and restricting their search space.

\textbf{Challenges in Leveraging Frontier Intelligence.} Given the limitations of prior work, we set out to build an optimizer with maximal search efficiency and minimal restrictions on its search space. Furthermore, given the trend of continually improving reasoning capabilities, we wondered, \textit{how could we build an optimizer that fully leverages frontier intelligence and continues to improve as models' reasoning capabilities grow stronger?} We hypothesized that by letting an agent---not a predefined algorithm---drive the search process, we could maximize the optimizer's ability to efficiently learn from sample data and improve with frontier intelligence.
% As frontier models continue to improve, we naturally wonder \textit{what is the best way to leverage these models' reasoning capabilities to optimize semantic query plans?} While harnesses have been used to guide agents and boost their performance in a variety of domains \cite{} an emerging trend is that frontier models outgrow the need for a harness in some cases \cite{}. We decided to test this hypothesis on semantic query plan optimization, but found that simply giving the agent a set of optimizations and letting it write and modify plans at will did not always lead to Pareto-optimal performance.

We found that a naive agent-driven approach is not effective. Simply giving an agent a set of optimizations and letting it write and improve plans based on plan-level observations did not always lead to Pareto-optimal performance. For example, if the agent observes low quality and high cost for a multi-operator plan, it cannot determine which operator(s) hurt quality and drove cost without fine-grained operator-level metrics. Furthermore, when \joy{optimizations} have interacting effects on plan performance (as in Figure~\ref{fig:systems_diagrams}, where using an expensive model in a downstream operator only improves plan quality \textit{after} the upstream operator is sufficiently well-optimized), condensed summaries of explored plans and performance statistics averaged over optimizations \cite{wei2026moar} prohibit the agent from learning nuanced operator interactions. Finally, without exploring the underlying dataset and intermediate plan outputs, even the strongest frontier model may fail to optimize operators to work well for the specific dataset. Thus, enabling frontier models to optimize semantic query plans requires careful co-design of the performance signals and optimizations provided to the agent.

\textbf{Our Approach.} To address the limitations of prior work, we present an agent-driven search framework (right column, Figure~\ref{fig:optimizer-taxonomy}). Our framework equips agents with fine-grained performance signals and lets them decide which plans to improve upon, which high-potential optimizations to try, and when to end optimization. \joy{Given the high cost of executing plans over an entire dataset and the complex trade-offs between operator optimizations, enabling efficient agent-driven optimization requires careful co-design of the agent optimizer and its environment for learning and gathering performance feedback.} To this end, we provide the agents with 1) operator-level performance feedback, 2) context of the full search trajectory, and 3) data exploration tools to gain a better understanding of dataset and operator input-output characteristics. \joy{Furthermore, we propose algorithms for creating better subset(s) of data for optimization, and techniques for ensuring the optimizer explores the optimization space thoroughly and lowers variance in final plan quality.} Finally, by using agents to \textit{drive} the search, our framework is also designed to benefit from improvements in frontier LLMs' reasoning capabilities. We implemented this framework as \textbf{RAPTOR}: a \textbf{R}obust, \textbf{A}gentic \textbf{P}erformance-informed \textbf{T}ask \textbf{O}ptimize\textbf{R} and demonstrate that it finds better plans than prior work with more efficient search across a diverse set of benchmarks.
% With full flexibility to explore the search space and access to these signals and tools, RAPTOR effectively learns complex optimization trade-offs and efficiently finds globally optimal plans.

In summary, our main contributions are:
\begin{itemize}
    \item An efficient agent-driven optimizer that \joy{learns from fine-grained signals to find} stable, high-quality, and low-cost plans.
    \item Evaluations on $4$ diverse workloads where RAPTOR outperforms a naive baseline, an agent baseline, and the current state-of-the-art optimizer MOAR \cite{wei2026moar}. RAPTOR achieved higher quality than any plan on MOAR's frontier in $28\%$ of queries, with an average $1.12\times$ quality improvement, and was $4.85\times$ cheaper than similar-quality MOAR plans. RAPTOR was also more efficient: $58\%$ of its plans improved the Pareto frontier of explored plans compared to $23\%$ for MOAR. In high-variance queries, RAPTOR achieved $1.23\times$ lower standard deviation in quality than MOAR. Finally, RAPTOR achieved these gains with $6.05\times$ and $2.89\times$ lower optimization cost and latency.
    \item Ablations showing RAPTOR's Exploration Checker (Section~\ref{sec:RAPTOR_design}) and lower-variance configuration improved its performance. Plan quality was lower ($0.94\times$ and $0.88\times$) and quality standard deviation was higher ($1.21\times$ and $1.46\times$) without these parts of the optimizer. % lower-variance configuration and Exploration Checker, respectively. 
    % \item Two additional algorithms that 1) allow RAPTOR to perform optimization without access to ground truth and 2) generate optimization data subsets that contain stronger optimization signal. RAPTOR matches $92\%$ of quality even without access to ground truth and optimization. Its sampling algorithm captures $46\%$ higher fraction of relevant samples in its optimization subset compared to random subsets and enables better optimization. 
\end{itemize}

%% file: sections/overview.tex
\begin{figure*}[!t]
    \centering
    \includegraphics[width=18cm]{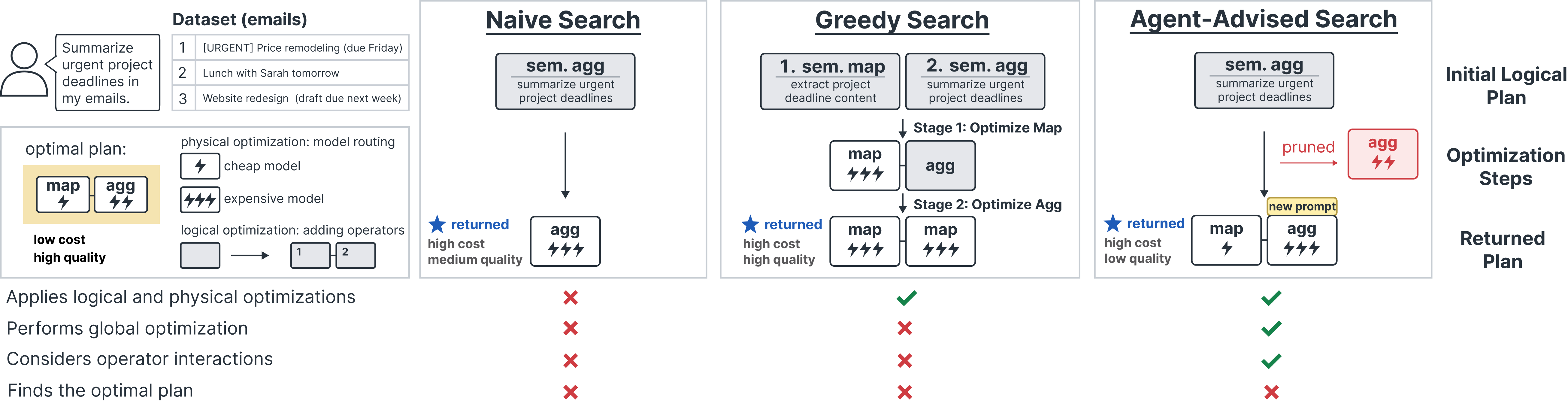}
    \caption{\joy{Search and performance of existing optimizers on an example query.} Each optimizer is initialized with a logical plan (grey). (Left) A naive optimizer can only apply physical optimizations and cannot find the optimal multi-operator plan. (Center) A greedy approach optimizes physical operators without considering logical structure. (Right) An optimizer with an agent inside a search algorithm optimizes the plan globally, but prunes away helpful optimizations.}
    \label{fig:systems_diagrams}
\end{figure*}
\section{Background and Motivation}
We provide an overview of semantic query processing systems and their optimizers. We illustrate their limitations and motivate our agent-driven optimizer, which we detail in Section~\ref{sec:RAPTOR_design}.

\subsection{Semantic Query Processing}
Semantic query processing systems execute \textit{semantic query plans}: directed acyclic graphs or pipelines of LLM-powered \textit{semantic operators} and relational operators. Recent systems such as Palimpzest \cite{liu2025palimpzest}, DocETL \cite{shankar2024docetl}, and LOTUS \cite{patel2025lotus} support a wide range of operators, including semantic and relational filters, maps, joins, and aggregates. These plans query over a collection of \textit{records} (e.g., emails), each defined by fields in its \textit{schema} (e.g., text body, sender information, attachments). Each query plan is specified by its logical plan and physical implementation. Relational operators are implemented with a deterministic function (e.g., a relational filter keeping records that contain the word ``project"). Semantic operators are parameterized by (1) the input schema and context given to the LLM (e.g., email body text and the subject), (2) the prompt describing the operator's semantic instruction (e.g., "keep this email if it mentions an urgent deadline"), and (3) the LLM model to execute the operator. The choice of model may span model families and capabilities. Smaller parameter-count models are often cheaper but yield lower quality, and vice versa for larger models. In this paper, we refer to these models as ``weak" / ``cheap" and ``strong" / ``expensive", respectively. Since semantic queries may invoke an LLM on thousands of records, each logical or physical change can greatly impact overall performance. Thus, significant effort has gone into building optimizers for this setting. %, which we discuss next. % We discuss these optimizers next.

\subsection{Semantic Query Optimization}\label{sec:semantic_query_optimization}
Semantic query plans can be optimized for quality, cost, and latency by applying logical or physical optimizations. Common logical optimizations include reordering, adding, merging, or splitting operators \cite{russo2025abacus, wei2026moar, sanmartino2026stretto, zhao2026larch, galois2025satriani, xiao2026kathdb}. The space of physical optimizations is far more diverse \cite{patel2025lotus, zeighami2025bargain, wei2026moar, russo2025abacus, wang2026jevdb, dorbani2025flockmtl, xiao2026kathdb}, but many systems only support basic physical optimizations such as selecting which LLM an operator uses. Optimizers vary in the set of optimizations they admit and in their scope. Systems like LOTUS \cite{patel2025lotus} only admit specific physical optimizations for targeted operators (e.g., model cascades for semantic filters and joins) while requiring programmers to tune the optimizations themselves. Others, like Abacus \cite{russo2025abacus}, admit a larger space of physical and logical optimizations and use a multi-armed bandit to search for the optimal plan on the programmer's behalf. Finally, newer optimizers like MOAR \cite{wei2026moar} place an agent within a search algorithm to partially or wholly rewrite queries given a fixed set of query rewrite directives. However, these existing optimizers are fundamentally constrained by 1) a limited space of optimizations and 2) an inefficient search algorithm. We demonstrate these limitations with an example query in Section~\ref{sec:existing_optimizer_limitations}. % and motivate the creation of a new optimizer to address these issues.
% Current semantic query optimizers are very different in the set of optimizations they admit and the scope of their optimization. 

% Many optimization frameworks have been developed with algorithmic or agentic approaches over varying sets of available optimizations. LOTUS \cite{patel2025lotus} applies a set of per-operator optimizations that use proxy scores to provide accuracy guarantees while reducing cost. MOAR \cite{wei2026moar} applies Monte Carlo Tree Search over a set of ``rewrites" (which includes logical plan and physical implementation optimizations) and uses LLM calls to select and write optimizations. Abacus for Palimpzest \cite{russo2025abacus} uses a Multi-armed Bandit algorithm to greedily optimize per-operator and a Pareto-Cascades algorithm that enables logical plan optimization.

\subsection{Limitations of Existing Query Optimizers}\label{sec:existing_optimizer_limitations}

Existing semantic query optimizers often incur high optimization overhead and fail to find the best plans (ones with high quality, low cost, low latency, and low variance). Consider a simple example query in Figure~\ref{fig:systems_diagrams} which aggregates all urgent project deadlines from a set of emails. The optimal physical plan for this query achieves low cost and high quality by decomposing the plan into a cheap semantic map followed by a moderately strong semantic aggregate. Even in this simple setting, we can demonstrate why existing optimizers may struggle to optimize this plan.

\joy{The earliest optimizers for semantic query plans primarily focused on physical optimization of operators in isolation \cite{patel2025lotus, liu2025palimpzest, trummer2025semjoin} (left column, Figure~\ref{fig:systems_diagrams}). As a result, when given a single-operator plan for this query (e.g., a semantic aggregate to summarize the urgent deadlines), they could not decompose the query to find the optimal multi-operator plan.}

\joy{Greedy optimizers (center column, Figure~\ref{fig:systems_diagrams}) can search the physical \textit{and} logical plan space \cite{russo2025abacus, shankar2024docetl, sanmartino2026stretto} but greedily optimize physical operators without considering their interactions, thus wasting significant search budget searching near local optima. In our example, this led to maximizing the quality of each operator in isolation and selecting a final plan which is unnecessarily expensive.}

Finally, recent optimizers leverage agents within the search algorithm in an effort to improve optimization efficiency and perform global optimization over the entire query plan \cite{wei2026moar, shankar2024docetl, cadenza2026ha} (right column, Figure~\ref{fig:systems_diagrams}). While this partially addresses limitations in prior work, placing the agent within a predefined search algorithm limits its freedom to navigate the search space. In our example, the harness from prior work \cite{wei2026moar} pruned the search space early and eliminated consideration of the optimal plan. Furthermore, its algorithm, which only allows the agent to test one optimization change per search step, makes the search slow and expensive.

\begin{table}[!t]
    \centering
    \small
    \caption{Categories of available optimizations.}
    \label{table:optimizations}
    \begin{tabular}{@{}lll@{}}
        \toprule
        \textbf{Level} & \textbf{Operator Type} & \textbf{Optimization} \\
        \midrule
        \multirow{2}{*}{Logical}
            & \multirow{3}{*}{All} & Operator addition/removal \\
            & & Operator merging/splitting \\
            & & Operator reordering \\
        \midrule
        \multirow{5}{*}{Physical}
            & Relational & Code instruction rewriting \\
            \cmidrule(l){2-3}
            & \multirow{4}{*}{Semantic}
            & Prompt rewriting \\
            & & LLM model routing \\
            & & Input schema modification \\
            & & Top-$k$ input reduction \\
        \bottomrule
    \end{tabular}
\end{table}

To address these limitations, our agent-driven approach searches over a large space of optimizations that remains unconstrained throughout its search. We summarize the categories of available optimizations in Table~\ref{table:optimizations} and discuss its full design in Section~\ref{sec:RAPTOR_design}. We built our optimizer on top of Palimpzest \cite{liu2025palimpzest} but note that our optimization framework can also be applied to other systems. Since the Palimpzest API did not expose all physical optimizations that our optimizer supports, we built an API wrapper over the Palimpzest operators to expose all optimizations. % Our API also copies Palimpzest's execution engine.

% For example, to reduce input cost for semantic operators, RAPTOR can apply a logical optimization by adding a free upstream filter to decrease the number of records read by the semantic operator. Or, RAPTOR can apply a logical and a physical optimization by adding an upstream semantic map to extract condensed information and use this shorter extracted field instead of the full original document as the input to the downstream semantic operator. RAPTOR can also reword the natural language semantic operator instructions and change the underlying model.

%% file: sections/algorithms.tex
\section{System Design and Algorithms}
We now present the design of our agent-driven optimizer. First, we discuss its search loop, performance signals, and tools. We then present an algorithm which extends optimization to settings without ground truth data. Finally, we describe a data sampling algorithm that provides a more informative optimization subset.

\subsection{Optimizer Design}\label{sec:RAPTOR_design}
\begin{figure}[!t]
    \centering
    \includegraphics[width=8cm]{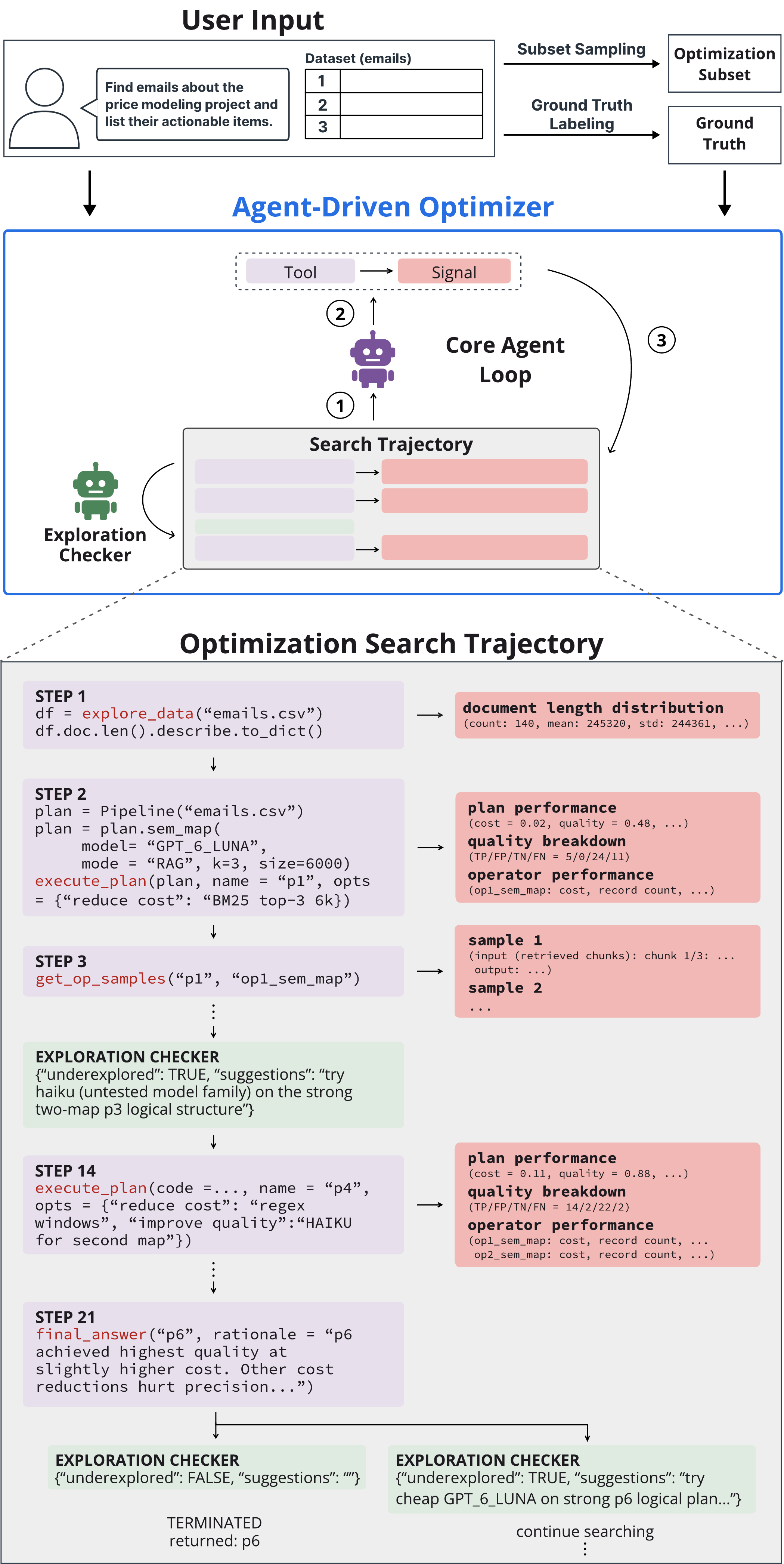}
    \caption{Our framework. A Core Agent (purple) reasons over its search trajectory and iteratively selects a tool call, whose output (red) is appended to the search trajectory. An Exploration Checker (green) provides optimization suggestions.}
    \label{fig:RAPTOR_design}
\end{figure}

\joy{Our optimizer requires only a natural language query and dataset as user input. An oracle ground truth algorithm provides labels when the query ground truth is unavailable (Section~\ref{sec:oracle_ground_truth_algorithm}) and a subset sampling algorithm builds the optimization subset (Section~\ref{sec:data_sampling_algorithm}). These are the inputs for the agent-driven optimizer (blue box, Figure~\ref{fig:RAPTOR_design}).}

\textbf{\textit{Core Design}}. Our agent-driven optimization framework consists of a \textit{Core Agent} that searches for a single high-quality, low-cost plan. The agent iteratively makes tool calls to explore the dataset, write new plans, and analyze plan performance on an optimization subset. At each step, the agent reasons over its entire search trajectory and identifies the next high-potential action. Unlike prior work, which explicitly optimizes for maximum quality or minimum cost (possibly with a target threshold on the other dimension), we provide the Core Agent with the \textit{intentionally underspecified} goal of finding the highest-quality plan at a worthwhile cost-quality trade-off. Since the Pareto frontier of plan performance is unknown \textit{a priori}, this gives the Core Agent flexibility in its search and lets the optimizer maximally leverage frontier intelligence at runtime. We also provide the agent with guidelines, such as starting with cheaper and simpler plans, and searching for generalizable optimizations instead of fine-tuning parameters that overfit on the optimization subset.

At each search step, the Core Agent is given its full search trajectory with all tool calls and outputs. It then selects and executes a tool call and observes the output, which is appended to the search trajectory. Throughout the search, the Core Agent has access to all tools listed in Table~\ref{table:agent_tools}. We emphasize that we do not restrict this set of tools or available optimizations and instead leverage the Core Agent's reasoning capabilities to select the highest-potential next step. \joy{For example, at each step, the Core Agent can call the $\texttt{execute\_plan}$ tool on a new plan with any number of optimizations from Table~\ref{table:optimizations}}. This flexibility enables the Core Agent to search over an unrestricted optimization space and fully decide what plans to improve upon, which optimizations to apply, when to explore the dataset and operator input-output pairs, and when to terminate search after finding a sufficiently high-performing plan. We analyze the efficiency gains from this flexibility in Section~\ref{sec:efficient_search}.

\begin{table}[t]
    \centering
    \small
    \caption{Core Agent tools and corresponding outputs.}
    \label{table:agent_tools}
    \setlength{\tabcolsep}{3pt}
    \renewcommand{\arraystretch}{1.15}
    \begin{tabular}{@{}p{0.25\columnwidth}
                      p{0.29\columnwidth}
                      p{0.40\columnwidth}@{}}
        \hline
        \textbf{Tool} & \textbf{Parameters} & \textbf{Output Observation} \\
        \hline
        \texttt{explore\_data} &
        Python query code,\newline
        Dataset specification (full or opt. subset) &
        Output of code on specified dataset \\
        \hline
        \texttt{execute\_plan} &
        Plan code,\newline
        Plan name,\newline
        Opts. description &
        Plan-level performance,\newline
        Quality breakdown,\newline
        Per-operator performance \\
        \hline
        \texttt{get\_op\_samples} &
        Plan, operator names &
        Input-output samples \\
        \hline
        \texttt{final\_answer} & 
        Plan name, Rationale &
        --- \\
        \hline
    \end{tabular}
\end{table}

\textbf{\textit{Rich Performance Signals.}} After each tool call, the Core Agent observes a fine-grained output signal (Table~\ref{table:agent_tools}, right column) that helps better inform its search by allowing it to gain context of the dataset, analyze optimization trade-offs, and identify current plan performance bottlenecks. The bottom of Figure~\ref{fig:RAPTOR_design} illustrates an example of the Core Agent loop of iterative tool calls (purple boxes) and corresponding output observations (red boxes).

For a data exploration tool call, the Core Agent can query the full dataset or optimization subset with Python code and print (i.e., observe) any output statistics. This provides valuable context on dataset characteristics and helps the Core Agent write better plans. For example, in Step 1, the Core Agent observes the document length distribution, which helps it select better parameters for chunking-based context reduction in a later step.

For plan execution, the Core Agent receives plan-level performance, operator-level performance, and quality breakdown statistics. All performance metrics are obtained from plan executions over the optimization subset. Quality is measured relative to the ground truth, or oracle labels if ground truth is not available. The quality breakdown depends on the user's specified query quality metric. For classification tasks, the Core Agent observes TP/FP/TN/FN counts (Step 2, Figure~\ref{fig:RAPTOR_design}). For summarization tasks, the Core Agent observes the number of summary points that are fully covered, partially covered, and not covered (decided by an LLM judge). These detailed signals help the Core Agent understand bottlenecks of current plans, such as attributing low quality to poor recall after observing a high false negative count, and then identifying the overly selective filter by observing its output record counts.

For operator input and output observations (Step 3, Figure~\ref{fig:RAPTOR_design}), the Core Agent receives up to $n_s = 5$ input-output samples of the selected operator. This helps diagnose the cause of quality issues, such as observing the output of an operator to improve its prompt. 

Together, these fine-grained signals enable better learning than performance gains averaged over optimizations or heuristics such as confidence bounds to rank plans \cite{wei2026moar, russo2025abacus}. We detail how these signals enable our optimizer to learn more efficiently in Section~\ref{sec:fine_grained_signals}.

While these rich signals help the Core Agent quickly identify high-potential optimizations, the agent sometimes ``gets stuck" in local minima or returns prematurely after quality plateaus while leaving many optimization categories untried. To mitigate these issues, we built the \textit{Exploration Checker} agent to help improve search coverage and prevent premature termination.

% \begin{figure}[!t]
%     \centering
%     \includegraphics[width=7cm]{figures/plan_summary_for_checker_short.png}
%     \caption{Example of a plan's performance summary given to the Exploration Checker.}
%     \label{fig:plan_summary_for_checker}
% \end{figure}

\textbf{\textit{Exploration Checker}}. The Exploration Checker improves search coverage by 1) suggesting new optimizations to the Core Agent after every $n_c = 3$ plans \joy{by default} and 2) preventing premature termination by rejecting the Core Agent's final answer if it judges the search as underexplored (up to $n_r = 2$ times \joy{by default}). For example, before Step 14 in Figure~\ref{fig:RAPTOR_design}, the Exploration Checker suggests trying a new model with a strong logical plan. Or, when the Core Agent attempts to return a plan in Step 21, the Exploration Checker may reject it and suggest trying a cheap model that did well earlier. % alternative that demonstrated high performance on a previous plan.

Since the role of the Exploration Checker is to help ensure optimization is well explored, we give it a condensed performance summary of the explored plans and guidelines on how to judge search sufficiency. Specifically, it receives per-plan and per-operator performance and quality metrics, as well as descriptions, written by the Core Agent, of the intended outcome for each optimization. These help the Exploration Checker understand the intended optimizations and evaluate the observed trade-offs. The Exploration Checker also receives general suggestions and judging guidelines, such as using observed plan performance to understand bottlenecks before suggesting optimizations, and checking that all high-potential optimizations have been tried before allowing termination.

We formalize the full search framework in Algorithm~\ref {alg:raptor}. To prevent unterminated search, we enforce a generous $B = 40$-step limit (provided to the Core Agent in its system prompt), after which the agent must return a plan (line 10). The optimization framework iterates through the following three stages per step:
\begin{enumerate}
    \item \textbf{Tool Call.} The Core Agent reasons over the search trajectory $\mathcal{T}$ to select an action $f_a$ and write the appropriate input $x$ for the action (line 3). % such as a plan if the action is plan execution.
    \item \textbf{Tool Execution.} The tool is executed and the output is appended to the search trajectory $\mathcal{T}$ (line 4).
    \item \textbf{Exploration Checker.} If the Exploration Checker is triggered, either periodically or after a final answer (line 5), it generates a suggestion given the condensed search trajectory $\mathcal{T'}$ (line 6). If the Exploration Checker does not reject the final answer (line 8), then the Core Agent's selected best plan is returned (line 9). 
\end{enumerate}

Lastly, quality variance is high for certain queries, such as classification tasks involving few positives. Thus, we also designed \textit{lower variance mode} which executes each plan $k = 3$ times (instead of once) and the agent is also instructed to find low-variance plans. The stability gain of this design is discussed in Sections~\ref{sec:lower_variance} and ~\ref{sec:ablations}.

\begin{algorithm}[t]
\caption{Agent-Driven Optimization algorithm}
\label{alg:raptor}
\begin{algorithmic}[1]
\Require Query $q$, dataset $D$, opt. subset $D'$, models $\mathcal{M}$, \joy{ground truth G}, check period $n_c$, reject limit $n_r$, agent LLM $L$, tools $\mathcal{A}$
\State $\mathcal{T} \gets []$ \Comment{initialize search trajectory}
\For{$t = 1, \ldots, B$}
    \State $(f_a, x) \gets \mathrm{CoreAgent}(q, \mathcal{T},
            \mathcal{A}, \mathcal{M}; L)$
            \Comment{$f_a \in \mathcal{A}$}
    \State $\mathcal{T}.\mathrm{Append}(f_a(x; D, D', \joy{G}))$
    \If{$f_a = \texttt{final\_answer}$
        or $|\mathcal{T}.\mathrm{plans}| \bmod n_c == 0$}
        \State $\text{suggestions} \gets
                \mathrm{ExplorationChecker}(\mathcal{T}', n_r; L)$
        \State $\mathcal{T}.\mathrm{Append}(\text{suggestions})$
        \If{$f_a = \texttt{final\_answer}$
            and $\text{suggestions} = \texttt{""}$}
            \State \Return $\text{best\_plan} = x$
        \EndIf
    \EndIf
\EndFor
\State \Return $\mathrm{select\_best\_plan}(\mathcal{T})$ \Comment{forced final answer}
\end{algorithmic}
\end{algorithm}

\subsection{Oracle Ground Truth Algorithm}\label{sec:oracle_ground_truth_algorithm} The optimizer in Algorithm~\ref{alg:raptor} requires ground truth labels to provide quality signal during the search. However, users may not have access to ground truth or it may be difficult to compute (e.g., for summarization). Thus, we designed a simple algorithm which uses an oracle LLM ensemble ($\texttt{gpt-6-sol}$ in our experiments) to generate missing ground truth (Algorithm~\ref{alg:oracle}). The algorithm consists of two stages: an initial stage where two independent proposers produce initial candidate labels for the fields $F$ given records $D$ (line 3), and then a potential second stage where a judge reconciles or revises the two answers per field $f_q$ to produce the final labels (lines 5-9). The judge is called to reconcile two disagreeing \textit{structured output} answers (e.g., a boolean, number, or formatted string) or to revise \textit{unstructured output} answers (e.g., a quote from a document) (line 6). The judge receives the same field descriptions as in the query, with some additional guidance on how to reconcile labels.

To maintain cheap labeling cost, we apply a few cost-saving strategies. First, we only create oracle labels for records in each query's optimization subset since only these records affect the optimizer's search. Second, for non-aggregation queries, we generate a record's ground truth labels for all queries in a single call (instead of once per query). Third, the judge receives short proposer answers and justifications, only reading full records as needed to resolve disagreeing answers or verify citations.

\algrenewcommand{\algorithmiccomment}[1]{\hfill{\footnotesize$\triangleright$ #1}}
\begin{algorithm}[!t]
\caption{Oracle Ground Truth algorithm}
\label{alg:oracle}
\begin{algorithmic}[1]
\Require queries $Q$; for each $q \in Q$: requested fields $f_q$, optimization subset $S_q$; LLM $L$
\State $X \gets \mathrm{get\_records\_and\_fields}(Q)$
\For{each $(D, F) \in X$}
  \State $A \gets L(D, F)$, \quad $B \gets L(D, F)$ \Comment{independent answers}
  \For{each $q$ with $D \subseteq S_q$ and $f_q \subseteq F$}
    \If{$\mathrm{judge\_needed}(A, B, f_q)$}
      \State $y \gets \mathrm{Judge}(D, A[f_q], B[f_q])$ \Comment{reconcile/revise}
    \Else
      \State $y \gets A[f_q]$ \Comment{auto-accept}
    \EndIf
    \State add $y$ to $G_q$
  \EndFor
\EndFor
\State \Return $\{G_q\}_{q \in Q}$
\end{algorithmic}
\end{algorithm}

\begin{algorithm}[t]
\caption{Subset Sampler algorithm}
\label{alg:subset_sampler}
\begin{algorithmic}[1]
\Require query text $q$, table $D$, subset size $k$, sampler LLM $L$
\State $\{(f^j,\, q_b^j,\, q_d^j,\, K^j,\, \alpha^j,\, m^j)\}_{j=1}^{J} \gets L(q, D, k)$ \Comment{$\sum_j m^j = k$}
\State $S \gets \emptyset$
\For{$j = 1, \dots, J$}
  \State $D^j \gets \{\, r \in D : f^j(r) \,\}$ \Comment{filter out irrelevant records}
  \For{$r \in D^j$}
    \State $s_{\text{sparse}}(r) \gets \operatorname{minmax}(\operatorname{minmax}(\operatorname{BM25}(q_b^j, r)) + |K^j \cap r|)$
    \State $s_{\text{dense}}(r) \gets \operatorname{minmax}(\cos(e(q_d^j), e(r)))$
    \State $s(r) \gets \alpha^j\, s_{\text{sparse}}(r) + (1-\alpha^j)\, s_{\text{dense}}(r)$
  \EndFor
  \State $S \gets S \cup \operatorname*{top-}\!m^j_{\,r \in D^j \setminus S}\; s(r)$ \Comment{select top-scoring new records}
\EndFor
\State \Return $S$
\end{algorithmic}
\end{algorithm}

\subsection{Subset Sampling Algorithm}\label{sec:data_sampling_algorithm} During optimization, the agents execute plans on the optimization subset to observe plan performance and reason about trade-offs. Therefore, the subset's composition greatly affects the performance signals the agents see and the resulting search behavior. To improve our search, we seek to construct an optimization subset that contains records relevant to the query and differentiates plans through their performances. Current approaches use random sampling, but the resulting subsets often include irrelevant and redundant records. For example, we may wish to exclude records that will be filtered by a query predicate. As another example, consider a classification query with few true positives in the dataset. We want our optimization subset to have sufficient true positives to provide meaningful insights on quality. To this end, we present a simple, one-shot LLM algorithm that cheaply constructs high-signal optimization subsets.
% For example, consider a dataset of housing prices and a query that is only about houses in a specific city. We would want our optimization subset to only contain records from that city.

To capture high-signal records, our algorithm 1) filters out definitively irrelevant records and 2) uses top-k selection according to a constructed \textit{relevance score} to select the subset from the remaining records. The full algorithm is shown in Algorithm~\ref{alg:subset_sampler}. We provide the LLM Subset Sampler with the natural language query text $q$ and a short sample of the dataset records $D$. It then produces the sampling parameters for the above two steps (line 1). Specifically, for the first filtering step, the Subset Sampler can write conditions $f$ on the values of certain fields (e.g., $\texttt{document["city"] == "Boston"}$). Note that this step does not include regex filtering since this may drop relevant records. Next, for the selection step, the Subset Sampler writes the embedding queries $q_b$ and $q_d$, keyphrases $K$, and weight parameter $\alpha$ to generate the relevance score. The relevance score is a combination of a sparse similarity score (from BM25 similarity and keyphrase hits, line 6) and a dense similarity score (from embedding similarity, line 7). The Subset Sampler can also generate many relevance scores by producing different parameter sets and allocating the total $k$ subset samples across these scores.

% Lastly, this algorithm only requires the natural language query text and does not need further handling from the user.

%% file: sections/evaluation.tex
\section{Evaluation}
We evaluated RAPTOR across a diverse set of workloads spanning legal, e-commerce, and medical domains with queries involving different data modalities, optimization challenges, and complexity. In Section~\ref{sec:results}, we demonstrate that, on all workloads, RAPTOR identified plans with Pareto-optimal cost-quality trade-offs while consistently having less optimization overhead than the state-of-the-art optimizer MOAR \cite{wei2026moar}. In Section~\ref{sec:efficient_search}, we analyze how RAPTOR's search efficiency enabled overhead savings. We conclude with an analysis of RAPTOR's ability to find more stable plans in Section~\ref{sec:lower_variance} and additional experiments in Section~\ref{sec:additional_experiments}.

% Given the inherent variability and limited controllability of LLM API latency, we focus on quality and cost as our main objectives. However, RAPTOR's framework can easily be extended to optimize for latency as well.

\subsection{Setup}\label{sec:setup}
\subsubsection{\textbf{Implementations}}
We ran RAPTOR and three baselines: a naive unoptimized baseline, an agentic baseline, and a state-of-the-art agentic optimizer MOAR \cite{wei2026moar}. The naive baseline is a simple, handwritten $\texttt{gpt-6-luna}$ plan that shows the obtainable quality without further optimizations. Its logical plan is also the starting plan for MOAR (following the simple logical structure of the original paper's starting plans). The agentic baseline is a one-shot LLM call that was asked to generate a high-quality plan at reasonable cost. It was given the same plan-writing guidelines as RAPTOR (minus its optimization search guidance) and a dataset sample. For RAPTOR and MOAR, we used $\texttt{gpt-5.6-terra}$ for agent LLM calls. All optimizers were given the same set of models (2 $\texttt{gpt-5.6}$ models, 2 $\texttt{gpt-6}$ models, 2 $\texttt{Claude-5.5}$ models, 3 $\texttt{Gemini}$ models). One exception is the Summary Haystack benchmark, where we swapped two $\texttt{Qwen-3.8}$ models for the $\texttt{Gemini}$ models which achieved near-perfect quality across all queries, making the optimization space degenerate.

All agent and plan execution costs were calculated based on input and output token usage. We applied the appropriate billing rates for long-context inputs and cached inputs when applicable. Due to MOAR's high optimization cost, we only ran it once per query on a budget of $10$ pipeline iterations. We note that although this is lower than the original paper's $40$ pipeline iterations, our experiments show that MOAR's limitations primarily stemmed from early search-space pruning and ineffective cost-saving parameter selection rather than insufficient iterations. In the latter half of MOAR's search, only $16\%$ of plans improved the cost-quality Pareto frontier and only $2\%$ raised quality. Thus, continued search would likely have incurred higher optimization cost without meaningfully improving its plan frontier.
% We ran RAPTOR on each query $3$ times to provide a more robust evaluation of its performance

All optimizations were performed on a subset of $40$ records sampled using the algorithm detailed in Section~\ref{sec:data_sampling_algorithm} (matching the subset size in \cite{wei2026moar}). Returned plans were executed $5$ times each on the full dataset (which contains the optimization subset). For benchmarks with large input size (CUAD, Sustainability), we restricted our full dataset to $140$ records (matching the full dataset size in \cite{wei2026moar}). Given the inherent variability of API latency for LLM calls, we focused on optimizing quality and cost. However, RAPTOR's framework can easily be extended to optimize for latency as well.

\subsubsection{\textbf{Benchmarks}}
We evaluated the systems on $4$ benchmarks. % For each benchmark, we describe the dataset, selection and construction of query tasks, and evaluation metrics.

\textbf{CUAD (Legal Analysis).} Each record is a legal contract with expert annotations identifying text spans for $41$ contract clauses. Query $1$ (identify all clauses and corresponding spans) was taken from the CUAD workload \cite{hendrycks2021cuad} in the MOAR paper \cite{wei2026moar}. We constructed $7$ additional targeted classification and span-extraction queries varying in selectivity, difficulty, and the number of clauses involved ($1$ or $2$). Success is measured by F1 score, counting records as correct if clause classification is correct and the span extraction, when needed, has Jaccard similarity with the ground truth $> 0.15$ (for Q1, matching MOAR's evaluation) or $> 0.5$ (for the remaining queries, matching CUAD's original evaluation).

\textbf{SemBench (E-Commerce)}. Each record is the product title, description, and image of a piece of apparel. We used $10$ queries from SemBench \cite{lao2026sembench} for the E-Comm use case at $2000$ scale factor, which involve textual and multimodal classification by product features (e.g., color, brand). We excluded three queries (2, 10, and 11) due to scarce or ambiguous positives (query $2$ only has five subjectively labeled positives, queries $10$ and $11$ ask for outfit combinations involving components with only one positive). Success is measured by F1 score and Adjusted Rand Index.

\textbf{Sustainability (Corporate ESG Reports).} Each record is a corporate ESG report \cite{dataneed2024companyreports}. We constructed $8$ queries that ask to identify reports containing certain sustainability initiatives, events, and certifications, with some also requiring span extraction. Queries vary in difficulty, numerical and textual reasoning required, and the number of predicates involved ($1$ or $2$). We generated ground truth using an ensemble of frontier models ($\texttt{gpt-6-sol}$, $\texttt{claude-sonnet-5.5}$) with rule-based or LLM-based reconciliation. Success is measured by F1 score, counting records as correct if classification is correct and span extraction, when needed, has Jaccard similarity $> 0.5$. 

\textbf{Summary Haystack (Automotive and Medical).} We used the queries from the news1 (automotive news) and conv1 (doctor-patient conversation) datasets, which ask to summarize recurring insights on specific subtopics and provide supporting citations \cite{laban2024summaryhaystackchallengelongcontext}. Because the original query wording underspecifies the definition of an insight, causing query plans to produce incorrect but reasonable insights, we appended an example true insight to help indicate the intended format. Success is measured by a joint score of citation F1 score and an LLM-judge ($\texttt{gpt-6-sol}$) insight coverage score.

\begin{figure}[!t]
    \centering
    \includegraphics[width=8cm]{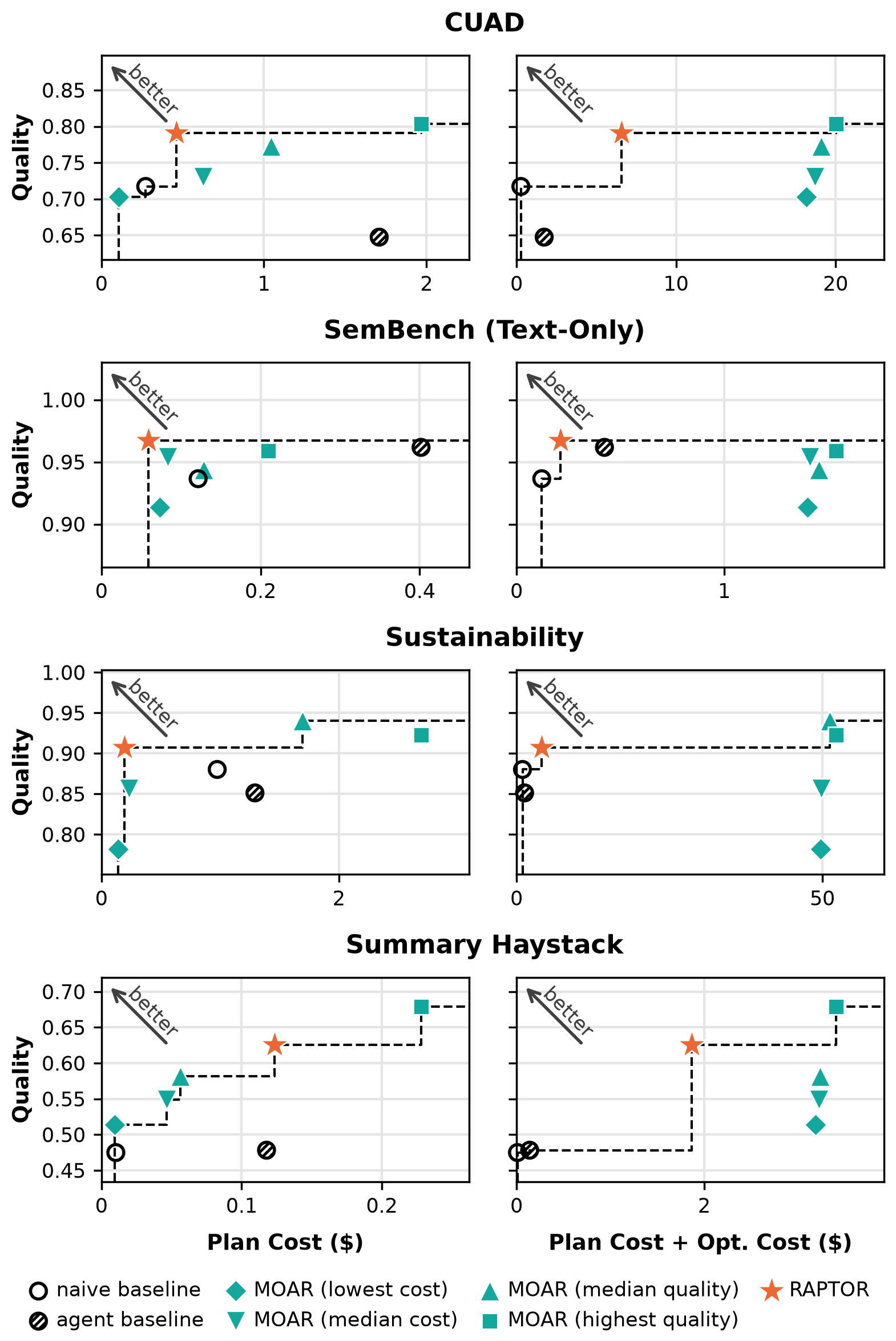}
    \caption{\joy{Plan performance comparison between RAPTOR, baselines, and MOAR on the full dataset per benchmark.}}
    \label{fig:plan_performance_plots}
\end{figure}

\begin{table*}[t]
    \centering
    \caption{\joy{Full dataset plan performance and optimization cost for RAPTOR versus MOAR ``match quality" and ``match cost" (determined by optimization subset performance). MOAR values are multiples of the corresponding RAPTOR average values.}}
    \label{table:match_RAPTOR_performance}
    \small
    \setlength{\tabcolsep}{5pt}
    \renewcommand{\arraystretch}{1.15}
    \begin{tabular}{l|cccccc|cccccc}
        \toprule
        & \multicolumn{3}{c}{\textbf{RAPTOR}}
        & \multicolumn{3}{c|}{
            \textbf{MOAR} {\footnotesize{(match quality)}}}
        & \multicolumn{3}{c}{\textbf{RAPTOR}}
        & \multicolumn{3}{c}{
            \textbf{MOAR} {\footnotesize{(match cost)}}} \\
        \cmidrule(lr){2-4}
        \cmidrule(lr){5-7}
        \cmidrule(lr){8-10}
        \cmidrule(lr){11-13}
        \textbf{Benchmark}
        & {\footnotesize\shortstack{\textbf{plan}\\\textbf{quality}}}
        & {\footnotesize\shortstack{\textbf{plan}\\\textbf{cost}}}
        & {\footnotesize\shortstack{\textbf{plan + opt.}\\\textbf{cost}}}
        & {\footnotesize\shortstack{\textbf{plan}\\\textbf{quality}}}
        & {\footnotesize\shortstack{\textbf{plan}\\\textbf{cost}}}
        & {\footnotesize\shortstack{\textbf{plan + opt.}\\\textbf{cost}}}
        & {\footnotesize\shortstack{\textbf{plan}\\\textbf{quality}}}
        & {\footnotesize\shortstack{\textbf{plan}\\\textbf{cost}}}
        & {\footnotesize\shortstack{\textbf{plan + opt.}\\\textbf{cost}}}
        & {\footnotesize\shortstack{\textbf{plan}\\\textbf{quality}}}
        & {\footnotesize\shortstack{\textbf{plan}\\\textbf{cost}}}
        & {\footnotesize\shortstack{\textbf{plan + opt.}\\\textbf{cost}}} \\
        \midrule
        CUAD
        & 0.775 & \$0.508 & \$6.980
        & $0.99\times$ & $2.38\times$ & $2.94\times$
        & 0.791 & \$0.461 & \$6.593
        & $0.95\times$ & $0.31\times$ & $2.76\times$ \\
        SemBench (text-only)
        & 0.967 & \$0.059 & \$0.210
        & $0.99\times$ & $3.57\times$ & $7.31\times$
        & 0.947 & \$0.100 & \$0.293
        & $0.97\times$ & $0.88\times$ & $5.15\times$ \\
        Sustainability
        & 0.904 & \$0.186 & \$4.080
        & $1.04\times$ & $14.24\times$ & $13.63\times$
        & 0.900 & \$0.169 & \$3.614
        & $0.91\times$ & $0.36\times$ & $14.25\times$ \\
        Summary Haystack
        & 0.618 & \$0.114 & \$1.867
        & $0.96\times$ & $1.15\times$ & $1.82\times$
        & 0.626 & \$0.123 & \$1.865
        & $0.90\times$ & $0.35\times$ & $1.73\times$ \\
        \midrule
        \textbf{Average}
        & 0.816 & \$0.217 & \$3.284
        & $1.00\times$ & $4.85\times$ & $6.17\times$
        & 0.816 & \$0.213 & \$3.092
        & $0.93\times$ & $0.39\times$ & $6.02\times$ \\
        \bottomrule
    \end{tabular}
\end{table*}
\subsection{Main Results}\label{sec:results}
We first compare RAPTOR against baselines on the benchmarks described in Section~\ref{sec:setup}. RAPTOR optimizes for the plan's cost-quality trade-off and returns a single plan, whereas MOAR optimizes for creating a cost-quality frontier and returns several plans\joy{, therefore requiring the user to select which plan to execute over the full dataset}. Thus, to compare RAPTOR against MOAR, we first looked at \joy{the plans on each MOAR frontier with the lowest cost, median cost, median quality, and highest quality on the optimization subset} (Figure~\ref{fig:plan_performance_plots}). We report plan performance as the average over $5$ executions on the full dataset. For RAPTOR, we averaged plan performances across the $3$ optimization trials per query to obtain query performance. Lastly, we averaged performance and optimization cost and latency across the queries in each benchmark to obtain benchmark results.

% We executed each plan $5$ times and measured the average quality and cost to obtain the per-plan performance for each system. For RAPTOR, we averaged the plan performances over the $3$ optimization trials per query to obtain the per query result. We then computed an average across all the queries in each benchmark to get an average benchmark plan cost and quality. Similarly, we averaged per-query optimization cost across all queries in the benchmark to get an average benchmark optimization cost.

\textbf{Against all baselines, RAPTOR consistently identified plans with higher quality and a better cost-quality trade-off.} Against the naive baseline and agentic baseline, RAPTOR achieved $1.09\times$ higher quality at $1.64\times$ lower plan cost and $1.12\times$ higher quality at $4.19\times$ lower plan cost, respectively. Thus, although RAPTOR incurred additional optimization overhead, it found higher-quality and cheaper plans \joy{whose execution cost scales with the full dataset size. RAPTOR is designed for large workloads where plan cost reduction outweighs optimization cost.} Notably, the agentic baseline did worse than the naive baseline because it favored expensive plans that did not improve quality. Thus, a well-designed agentic optimization framework is needed to successfully learn the cost-quality trade-off. Against MOAR, RAPTOR also found plans with better cost-quality trade-offs. Averaged across all benchmarks, RAPTOR achieved similar quality to MOAR's median quality plan ($1.02\times$ higher) at $3.48\times$ lower plan cost. Compared to MOAR's median cost plan, RAPTOR achieved $1.06\times$ higher quality while still maintaining $1.18\times$ lower cost. Even against MOAR's highest-quality plan, RAPTOR remained competitive, achieving $98\%$ of MOAR's highest quality at $6.08\times$ lower plan cost. Lastly, RAPTOR also performed strongly on the multimodal workloads ($6$ SemBench queries) with $1.22\times$ higher quality than the naive baseline and similar quality at $1.51\times$ lower cost than the agentic baseline.

\textbf{To better evaluate RAPTOR against MOAR, we compared RAPTOR with the ``closest" MOAR plans in Table~\ref{table:match_RAPTOR_performance}.} Specifically, per query, we first identified the MOAR ``match quality" plan: its cheapest plan with at least RAPTOR's quality \joy{on the optimization subset}. We then averaged performance results over the queries where MOAR met RAPTOR's \joy{optimization subset} quality. Averaged across all benchmarks, \joy{MOAR achieved the same quality but required $4.85\times$ higher plan cost and $6.17\times$ higher total cost. Even when considering all plans on MOAR's frontier,} MOAR failed to meet RAPTOR's quality in $28\%$ of queries, where RAPTOR achieved $1.12\times$ higher quality than MOAR's highest \joy{full dataset }quality plan.

Similarly, we compared against the MOAR ``match cost" plan: its highest-quality plan that does not exceed RAPTOR's plan cost \joy{on the optimization subset. Averaged across all benchmarks, MOAR dropped $7\%$ in quality to match RAPTOR's plan cost. These plans were cheaper and reflect how improving quality generally requires much higher plan cost. RAPTOR closed this quality gap more efficiently at only $2.56\times$ higher plan cost (while MOAR required $4.85\times$)}. In the $4$ queries where MOAR did not meet RAPTOR's plan cost, RAPTOR still achieved $1.03\times$ higher quality at $1.74\times$ lower plan cost than MOAR's cheapest plan.

\textbf{Finally, RAPTOR achieved these gains while incurring $\mathbf{6.05\times}$ lower optimization cost and $\mathbf{2.89\times}$ lower optimization latency.} RAPTOR's optimization cost was significantly cheaper for the easiest workload ($8.87\times$ cheaper on SemBench) and for the largest input size workload ($12.77\times$ cheaper on Sustainability). This is due to RAPTOR's higher efficiency in learning the performance trade-offs over the optimization space and its dynamic stopping rule, which we discuss in more detail in Section~\ref{sec:efficient_search}.

\begin{figure}[!t]
    \centering
    \includegraphics[width=8cm]{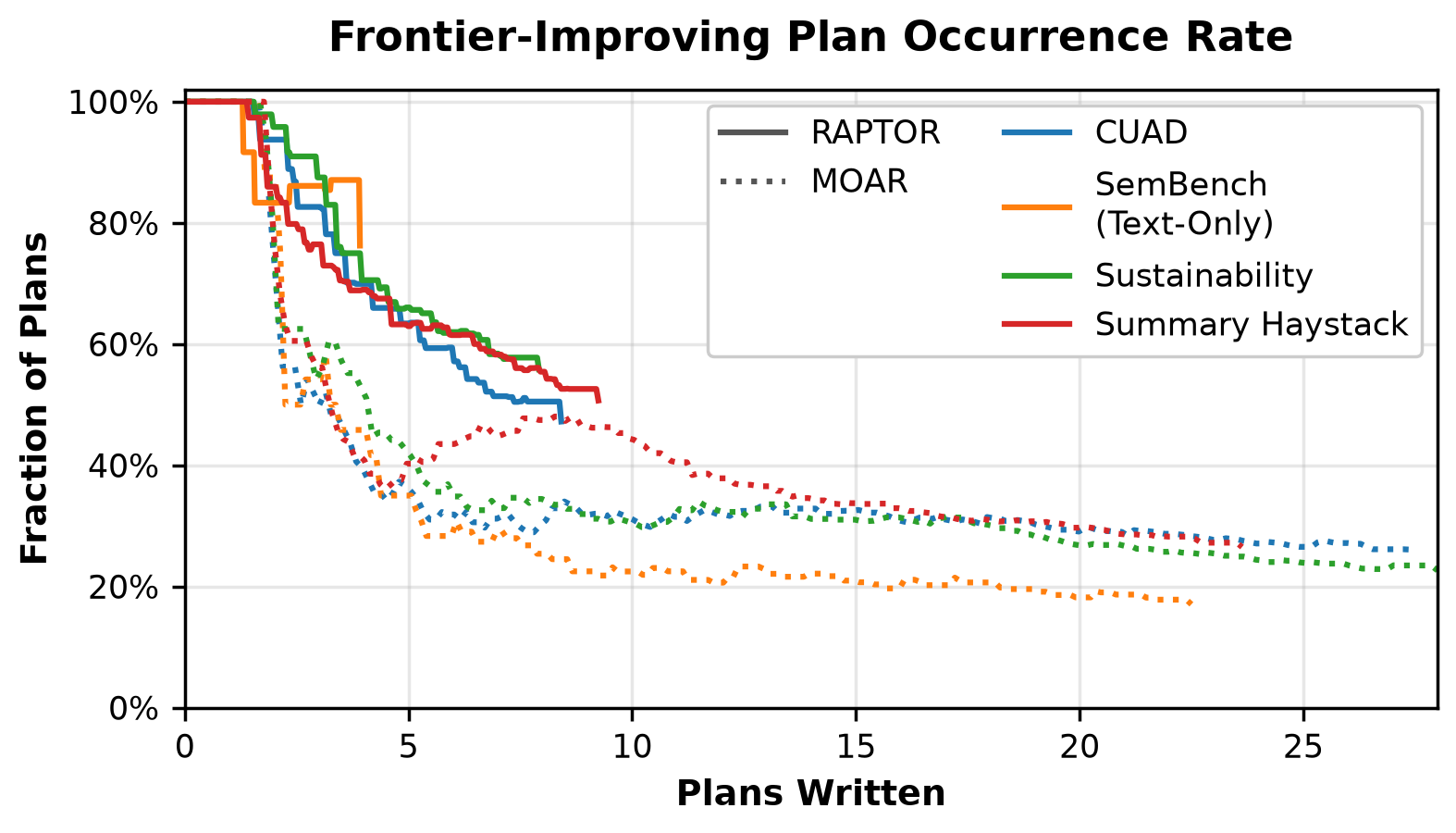}
    \caption{Fraction of searched plans that improve the cost-quality Pareto frontier (not dominated by previous plans).}
    \label{fig:frontier_improvement_rate}
\end{figure}

\subsection{RAPTOR Searches More Efficiently}\label{sec:efficient_search}
As discussed in Section~\ref{sec:results}, RAPTOR identified high-performing plans at significantly lower optimization cost. This is enabled by RAPTOR's search efficiency throughout the entire optimization process, as illustrated in the high frontier-improvement rate in Figure~\ref{fig:frontier_improvement_rate}. This figure shows each system's cumulative fraction of explored plans that have improved the cost-quality Pareto frontier, normalized by the average number of plans written for each benchmark. RAPTOR consistently found more plans that improved upon the cost-quality frontier and thus could terminate optimization after fewer explored plans. This search efficiency is due to RAPTOR's 1) dynamic stopping, 2) joint optimization over an unrestricted search space, 3) fine-grained performance signals, and 4) effective allocation of optimization cost.

\begin{figure}[t]
    \centering
    \includegraphics[width=8cm]{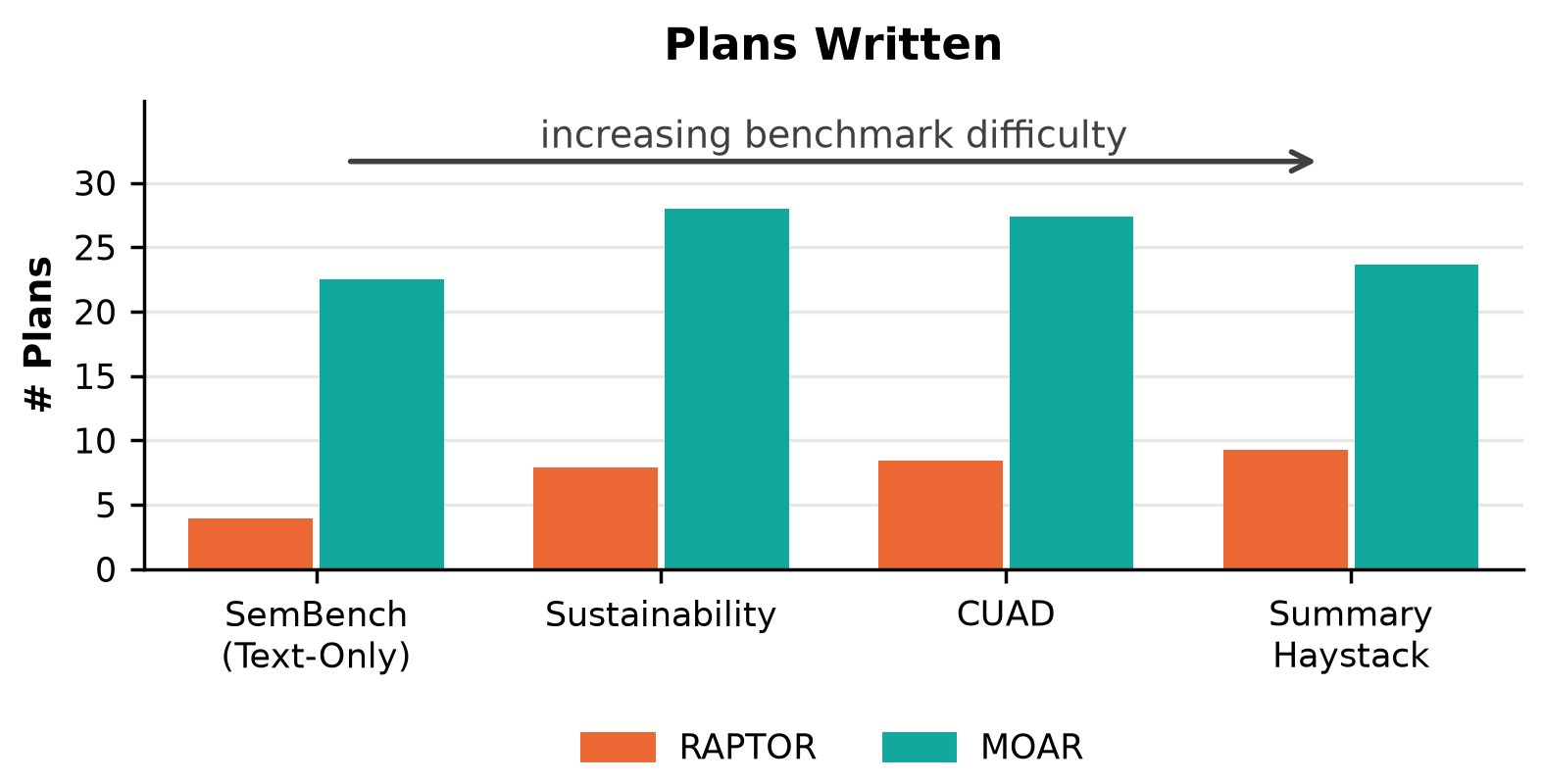}
    \caption{Average plans written per benchmark. Benchmarks are ordered in increasing difficulty (decreasing naive and agentic baseline average plan quality).}
    \label{fig:plans_written_plot}
\end{figure}

\subsubsection{\textbf{Dynamic Stopping.}}
RAPTOR concludes search when the agents believe the optimization space is well explored. Thus, by using this dynamic stopping rule instead of a fixed number of optimization steps, RAPTOR 1) saved significant optimization cost by preventing unnecessary exploration when performance was already saturated or plateaued, and 2) prevented ending optimization prematurely. We set a generous $40$-step limit to prevent unterminated optimizations, but all RAPTOR searches finished before this limit. This performance-based stopping rule is essential to achieving search efficiency across a wide range of workloads. Challenging workloads require longer optimization, while easier workloads can achieve high quality with minimal steps. As illustrated in Figure~\ref{fig:plans_written_plot}, RAPTOR wrote more plans for harder queries. In the easiest text-only SemBench queries, RAPTOR only wrote $3.9$ plans on average. For the hardest Summary Haystack queries, RAPTOR averaged $9.3$ plans. By comparison, MOAR always wrote significantly more plans since it uses a fixed stopping rule, averaging $3.78\times$ more plans than RAPTOR.

\textbf{By stopping once the search space is well explored, RAPTOR achieved a higher Pareto frontier improvement rate. }Figure~\ref{fig:frontier_improvement_rate} shows that, averaged across workloads, $58\%$ of RAPTOR plans are frontier-improving while only $23\%$ of MOAR's are. This gap is larger on the easier text-only SemBench queries (RAPTOR's $76\%$ versus MOAR's $17\%$). Furthermore, for the other more challenging benchmarks that required longer optimization, RAPTOR still maintained a high Pareto improvement rate throughout its search. $38\%$ of RAPTOR plans written in the second half of optimization improved the frontier while only $16\%$ of MOAR's plans did.

\subsubsection{\textbf{Joint Optimization Over an Unrestricted Search Space.}}\label{sec:joint_opt_unrestricted} RAPTOR achieves high search efficiency by effectively leveraging its agents' strong reasoning capabilities to jointly navigate the cost and quality trade-offs. RAPTOR has access to an unrestricted space of operator- and plan-level optimizations, which guarantees that it never eliminates potentially Pareto-optimal plans from its search space. RAPTOR can also improve upon any plan with any optimization(s) (as opposed to applying a single optimization to an algorithm-selected plan as in previous works), which gives it the flexibility to quickly pursue the highest-potential optimizations.

% RAPTOR was able to consistently identify more Pareto-improving plans by leveraging the strong reasoning capabilities of frontier LLMs in its agentic framework. It can flexibly take high-potential search steps over a large, \textit{unrestricted} optimization space while \textit{jointly} navigating the cost and quality trade-offs. Specifically, RAPTOR has access to both operator and plan-level optimizations and can apply multiple optimizations per step to improve upon any previous plan. Furthermore, RAPTOR reasons over current plan performances to understand the cost-quality trade-offs, allowing it to pursue quality \textit{and} cost objectives jointly (e.g., apply both cost-saving and quality-improving optimizations to reduce cost without dropping too much in quality). Lastly, by maintaining an unrestricted search space, we guarantee that RAPTOR never eliminates potentially Pareto-optimal plans from its search space.

%Thus, this flexible, agent-driven framework allows RAPTOR to quickly explore the optimization space and identify the best models, logical structures, and operator parameters.
On $10$ queries, RAPTOR successfully wrote a deterministic Python UDF filter to reduce input to a downstream semantic operator by an average of $62\%$, thus reducing plan cost. By contrast, MOAR never explored filtering with a UDF because it was either not available (MOAR can only use this optimization when the downstream operator is a semantic filter) or it was not selected.

\begin{figure}[!t]
    \centering
    \includegraphics[width=8cm]{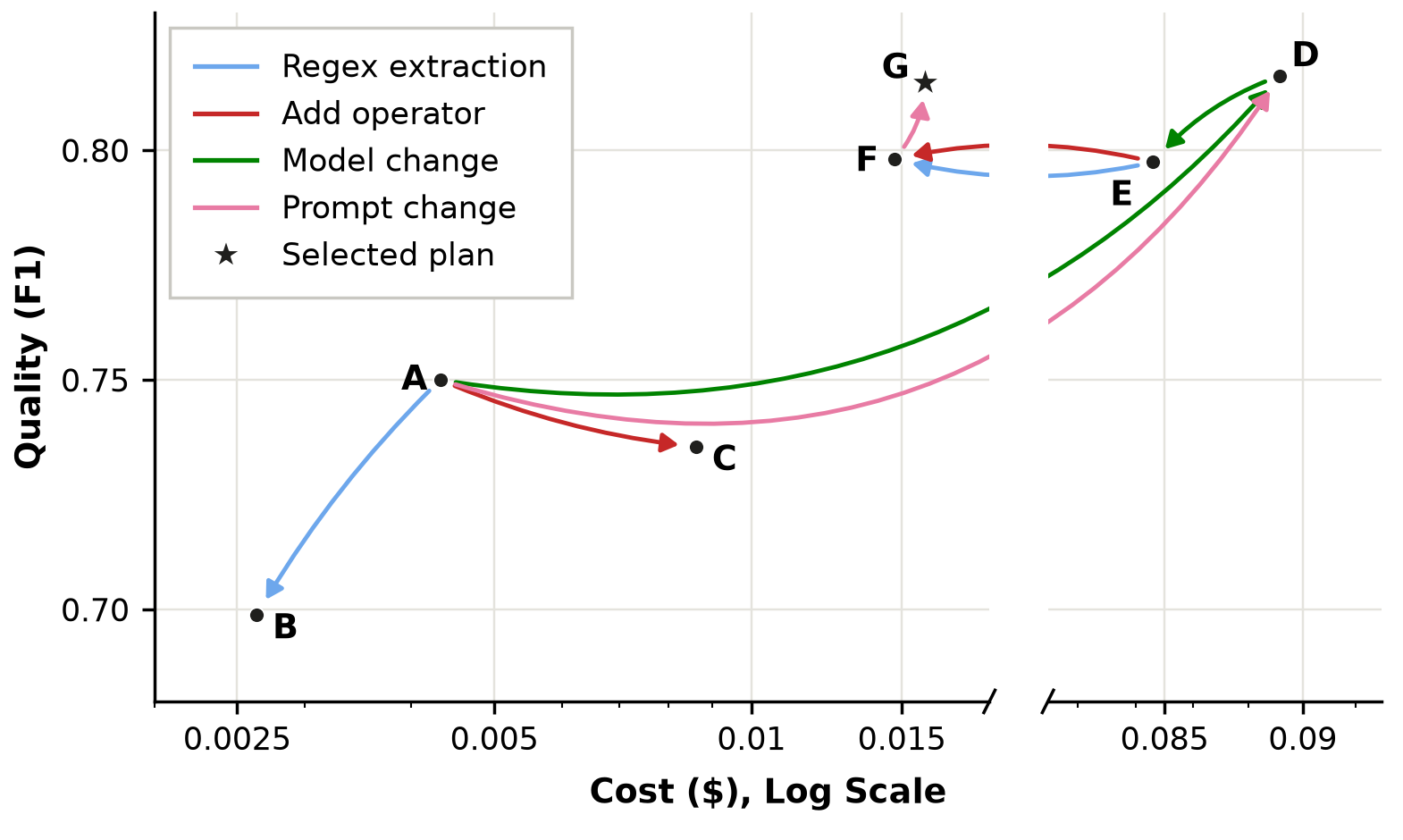}
    \caption{RAPTOR's plan search on Summary Haystack conv1 Q3. Plans are labeled in chronological order. Arrows indicate the optimizations that were applied to create each new plan.}
    \label{fig:Q3_trajectory}
    % RAPTOR's optimization subset performance on Summary Haystack conv1 Q3.
\end{figure}

To illustrate how RAPTOR effectively navigates the cost-quality trade-offs in its multi-operator plans, we present its search in Summary Haystack conv1 Q3 as a case study (Figure~\ref{fig:Q3_trajectory}). This query asks to summarize recurring points about medication review across doctor-patient conversations. The search trajectory highlights two main insights about RAPTOR's efficient search. First, RAPTOR often applies multiple optimizations at once, allowing it to navigate the search space in fewer steps. For example, plan D builds off plan A by applying two optimizations: switching to a stronger model and adding more detailed instructions in the prompt. Second, RAPTOR is effective at understanding the \textit{interactions between operators} to evaluate which optimizations still have high potential, \textit{even if they previously hurt performance}. For example, starting from plan A (a single aggregate on a cheap model), adding regex context reduction (plan B) or adding an upstream semantic map to extract a smaller, targeted context (plan C) both reduced quality. Still, RAPTOR reasoned that these optimizations could reduce cost while maintaining quality if the aggregator's model is sufficiently strong. Thus, it applied both optimizations again on plan E (a single aggregate on a strong model) to obtain plan F, which successfully reduced cost by $5.76\times$ while maintaining quality. In contrast, due to model pruning, MOAR stopped trying strong models on the aggregator and its highest-quality plan was $1.26\times$ lower quality than RAPTOR's.

RAPTOR's effective learning over this large, unrestricted search space is enabled by its fine-grained performance signals, which we analyze in the following section.

% We use Sustainability Q8's search trajectory, shown in Figure~\ref{fig:search_path_Q8}, as a case study to illustrate how this flexible search design allows RAPTOR to quickly identify cheap and high-quality plans. First, we see that the agent often applies multiple optimizations at once. For example, plan $5$ builds from plan $1$ and applies two optimizations: a model change and switching to full document input. Second, we see that the agent is effective at understanding which optimizations have high potential. For example, although plan $3$ had lower quality than plan $1$, RAPTOR still reasoned that the regex filter applied to plan $3$ has high potential to decrease cost without dropping quality, and thus also applied it to plan $7$. Similarly, although plan $8$ has lower quality than plan $7$, RAPTOR reasoned that plan $8$'s more explicit prompt helps improve precision, and thus applied it to plan $10$ as well. On the other hand, MOAR only applies one optimization per plan and is slower at identifying plan improvements. Its final plans weren't found until the $20\text{th}$ and $26\text{th}$ plans. 

\subsubsection{\textbf{Fine-Grained Performance Signals.}} \label{sec:fine_grained_signals}
We enrich RAPTOR with robust, fine-grained performance signals and tools (Section~\ref{sec:RAPTOR_design}). This enables its agents to successfully identify performance bottlenecks and learn operator interactions and dataset characteristics to better guide its search, which we expand upon below.
% We enrich RAPTOR's learning with robust, fine-grained performance signals. First, in addition to plan quality and cost, we also provide RAPTOR with per-operator statistics (input/output record counts, latency, cost) and plan quality breakdown (e.g., TP/FP/TN/FN counts when the metric is F1). Second, we equip RAPTOR with data exploration tools (explore the dataset and observe sample operator input-output pairs) to better inform its optimization parameter selection. Third, we provide the Core Agent with the full search trajectory of written plans, detailed performance statistics, and tool call outputs. Fourth, we execute each written plan $3$ times to provide a more robust quality signal. Used together, RAPTOR successfully learns performance bottlenecks, operator interactions, and dataset characteristics to better guide its search.

\textbf{1. Per-operator statistics and quality breakdown help RAPTOR understand performance bottlenecks}. For example, in Sustainability Q1, RAPTOR observed a filter's input/output record count and noticed it was not very selective, so it applied a regex-window context reduction in the next plan to help reduce cost. Or, in filter tasks, the Exploration Checker cited false negative and false positive counts in its suggestions to target recall or precision. 

\textbf{2. Data exploration tools allow RAPTOR to select optimization parameters that are better suited for the specific query and dataset}. For example, in CUAD Q7, where initial plans poorly extracted evidence spans, RAPTOR checked the operator's input-output pairs via a tool call and improved its prompt for better evidence extraction. As another example, RAPTOR checked the dataset length distribution to select better parameters for top-k chunking context reduction. Averaged across returned plans that use top-k reduction, RAPTOR reduced $73\%$ of input text while MOAR only reduced $20\%$. In these plans, RAPTOR matched or beat MOAR's quality while incurring lower cost.

\textbf{3. Access to the full search trajectory allows RAPTOR to learn more nuanced optimization behaviors.} By comparison, prior works' performance statistics are averaged across optimizations and lose the details that lead to optimization opportunities. As illustrated in Section~\ref{sec:joint_opt_unrestricted} and Figure~\ref{fig:Q3_trajectory}, some optimizations only perform well when other optimizations are present. More generally, optimizations can have varying impact depending on other plan characteristics. Thus, it is crucial to provide an uncompressed signal on plan performances in order for the optimizer to learn the complex mapping from optimizations to plan performance. % Lastly, we note that although the Exploration Checker receives a more condensed search trajectory than the Core Agent, it still sees the per-plan optimizations and performance metrics.

\textbf{4. Multiple executions per plan offers a more robust signal on plan quality} and additionally provides signal on plan variance. We discuss these benefits in detail in Section~\ref{sec:lower_variance}.

\begin{figure}[t]
    \centering
    \includegraphics[width=8cm]{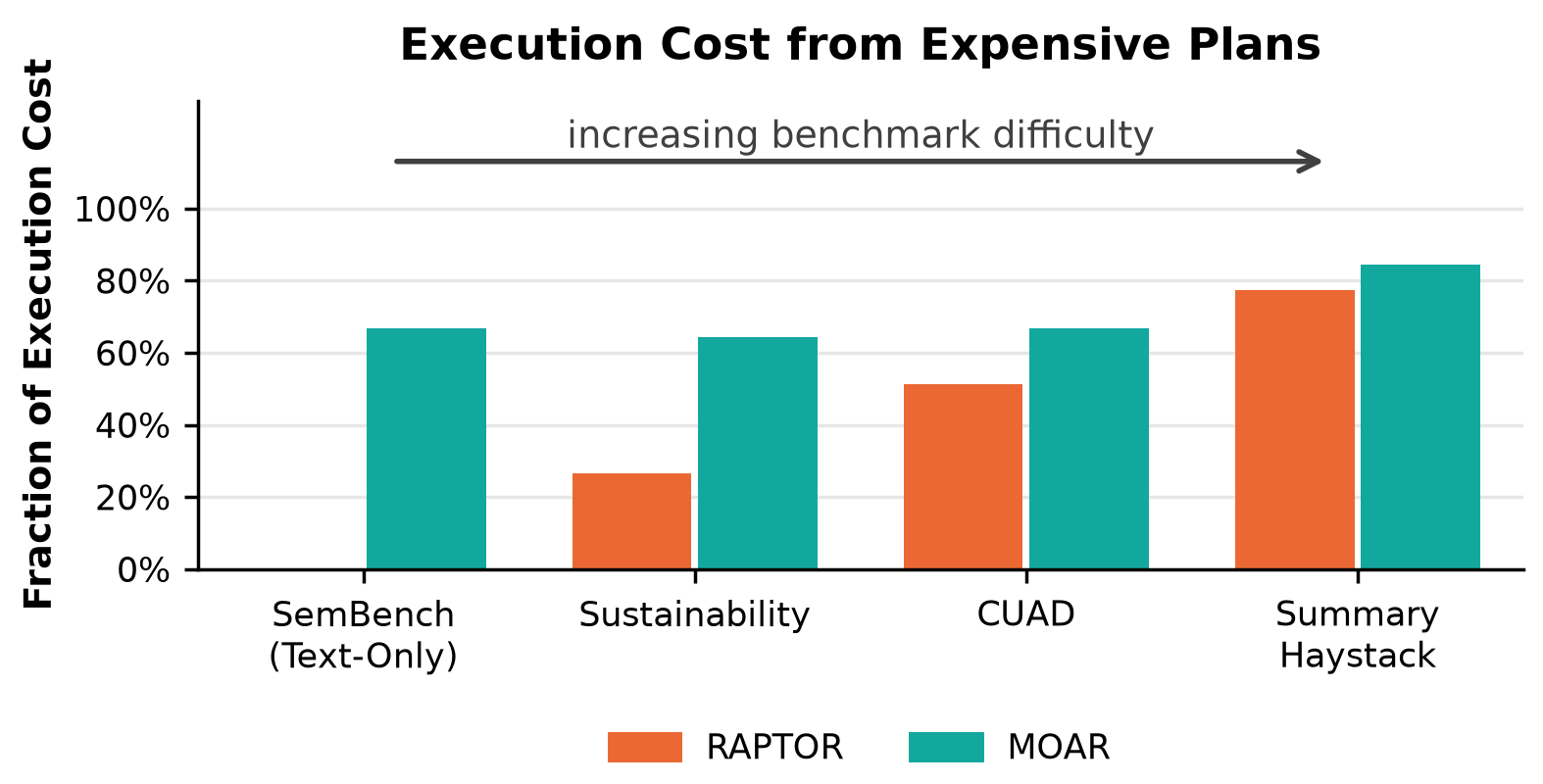}
    \caption{Fraction of execution cost from plans using expensive models. Benchmarks are ordered in increasing difficulty (decreasing naive and agentic baseline average plan quality).}
    \label{fig:execution_cost_allocation}
\end{figure}
\subsubsection{\textbf{Efficient Allocation of Optimization Costs.}} RAPTOR also reduced optimization cost by more effectively choosing when to explore expensive plans. Specifically, RAPTOR explored a large number of cheap plans before trying expensive plans for quality improvement (e.g., with a stronger model, without context reduction). This prevented unnecessary exploration of expensive plans when cheap plans could already obtain high quality.
% combined with other optimizations

\textbf{Averaged across all benchmarks, RAPTOR's explored plans were $\mathbf{1.62\times}$ cheaper than MOAR's}, with the most significant savings on the easiest text-only SemBench queries ($2.19\times$ cheaper) and the largest input size Sustainability queries ($4.34\times$ cheaper). RAPTOR's better cost allocation between cheap and expensive plans is also illustrated in Figure~\ref{fig:execution_cost_allocation}, where benchmarks are ordered in increasing difficulty according to naive and agentic plan quality. For all benchmarks, RAPTOR spends a smaller fraction of its execution cost on expensive plans. Furthermore, on easier queries, RAPTOR spent less on expensive plans since it was able to achieve high quality by optimizing cheap plans.

\begin{table}[!t]
    \centering
    \small
    \setlength{\tabcolsep}{5pt}
    \caption{Quality standard deviation (std) across $\mathbf{5}$ executions per plan on the top $\mathbf{50\%}$ highest-variance queries. RAPTOR values are arithmetic averages of its std. MOAR values are geometric averages of its std multiples relative to RAPTOR.}
    \label{table:variance_summary}
    \begin{tabular}{lc|cc}
        \toprule
        & & \multicolumn{2}{c}{\textbf{Quality std}} \\
        \cmidrule(lr){3-4}
        \textbf{Benchmark} & \textbf{\# queries}
        & \textbf{RAPTOR} & \textbf{MOAR} \\
        \midrule
        CUAD
        & 2 & 0.028 & 2.62$\times$ \\
        Sustainability
        & 2 & 0.044 & 1.51$\times$ \\
        Summary Haystack
        & 19 & 0.051 & 1.11$\times$ \\
        \midrule
        \textbf{All queries}
        & 23 & 0.049 & 1.23$\times$ \\
        \bottomrule
    \end{tabular}
\end{table}

\subsection{RAPTOR Achieves More Stable Performance}\label{sec:lower_variance}
We evaluated the stability of RAPTOR's plans by measuring their quality standard deviation on the top $50\%$ highest-variance queries (Table~\ref{table:variance_summary}). Variance in plan quality often arises from challenging input documents or classification tasks with a low number of positive inputs, which cause plan performance to fluctuate. We report plan quality standard deviation across $5$ executions per plan. For query results, we averaged this standard deviation over the three RAPTOR trials per query and over all MOAR frontier plans per query. On average, RAPTOR's optimized plan quality had $1.23\times$ lower standard deviation than MOAR's Pareto frontier plans. Excluding two Summary Haystack queries where MOAR had lower variance in plan quality but was significantly below RAPTOR's plan quality, RAPTOR's standard deviation was $1.35\times$ lower than MOAR's.

RAPTOR was able to identify plans with more stable performance because we explicitly included variance reduction as one of its objectives and executed each plan multiple times during optimization to observe its variance. Executing the plan more than once prevented the agent from being misled by a plan that happened to score above average on a single execution. Across all searched plans, $78\%$ did not have identical quality across the three executions and $48\%$ had a quality range $\geq 10\%$ of the plan's median quality. In the highest-variance Summary Haystack queries, $51\%$ of plans had a quality range  $\geq 20\%$ of the plan's median quality. This variance signal was especially valuable when a plan's quality range over the three executions contained the best mean plan quality observed so far (which occurred in $26\%$ of plans), because this informed RAPTOR that the new plan was not necessarily higher quality.

\subsection{Additional Experiments}\label{sec:additional_experiments}
\subsubsection{Ablations}\label{sec:ablations}
\begin{figure}[!t]
    \centering
    \includegraphics[width=8cm]{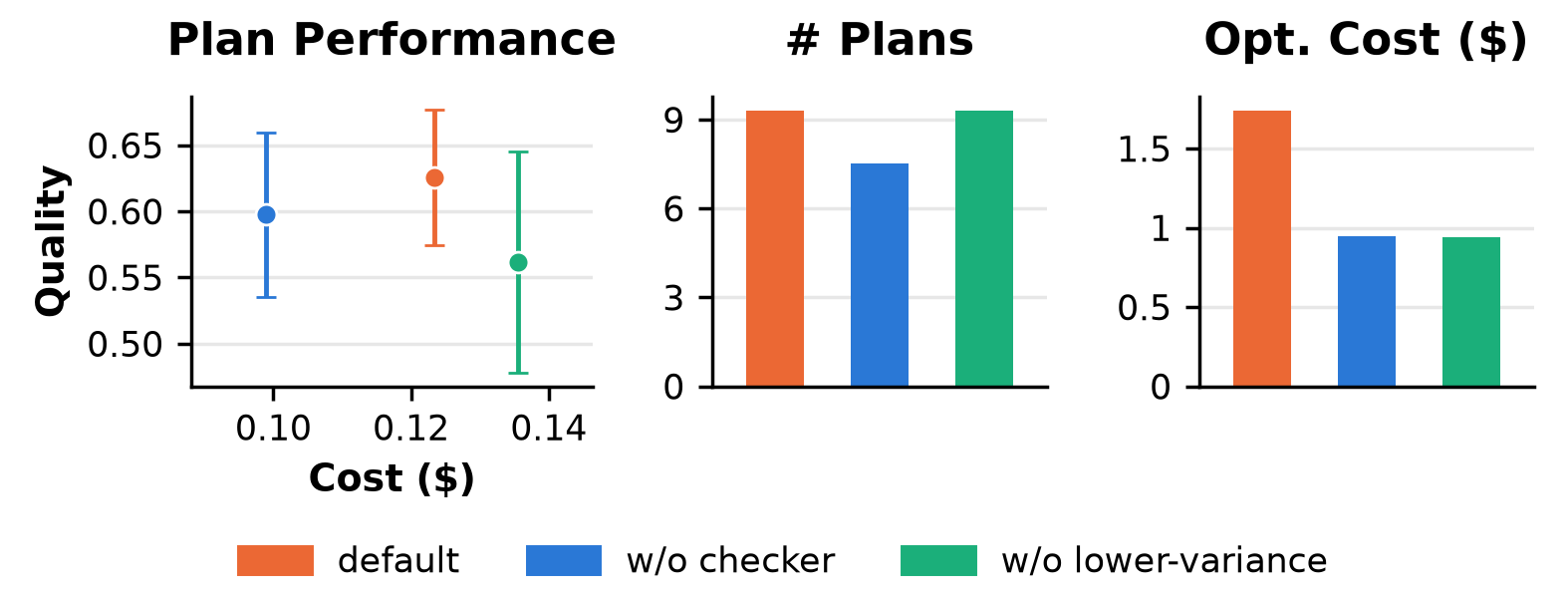}
    \caption{Ablation Results on Summary Haystack, with $\mathbf{3}$ runs per arm. $\mathbf{\pm1}$ std bars are drawn in the left plot.}
    \label{fig:ablation_summary}
\end{figure}
We present an ablation study to isolate the gain from RAPTOR's Exploration Checker and lower-variance mode (Section~\ref{sec:RAPTOR_design}).  Results are summarized in Figure~\ref{fig:ablation_summary}. Due to the expensive nature of running these benchmarks, we only ran the ablation on the most challenging and highest-variance benchmark, Summary Haystack. We ran $3$ searches without the Exploration Checker and $3$ searches with lower-variance mode turned off.

With lower-variance mode off, on average, plan quality was lower ($0.88\times$) and plan cost was higher ($1.15\times$). Performance was also less stable (plan quality standard deviation was $1.46\times$ higher). Without multiple executions of each plan, RAPTOR learned from a noisier signal. Notably, it explored a similar number of plans but the resulting performance was weaker. The plans not only had higher variance, but were also more expensive and lower quality. Thus, although executing an explored plan multiple times incurred higher optimization cost, it provided worthwhile quality signal.

Without the Exploration Checker, plan quality dropped slightly ($0.94\times$) and quality standard deviation rose ($1.21\times$). The average number of explored plans was also lower, indicating the Exploration Checker tends to push search further to ensure the optimization space is well explored and high-potential optimizations are not missed. Averaged across all explored queries in the main results, the Exploration Checker made $3.3$ suggestions and applied $0.83$ rejections per run. In these suggestions, it proposed optimization compositions that the Core Agent missed, such as trying an unexplored model family or combining two helpful optimizations from different plans. Among the runs with at least one rejection, $45\%$ had a subsequent frontier-improving plan and $10\%$ had a subsequent frontier-dominating plan. Thus, although the Exploration Checker's suggestions sometimes did not meaningfully improve plan performance, it served as a cheap guard (only $5\%$ of total optimization cost) to ensure the exploration space is sufficiently explored.

\begin{table}[t]
    \centering
    \small
    \setlength{\tabcolsep}{3pt}
    \renewcommand{\arraystretch}{1.2}
    \caption{RAPTOR performance using oracle-labeled ground truth, relative to the original performance. Oracle cost is relative to optimization cost with oracle-labeled ground truth.}
    \label{table:oracle_performance_summary}
    \begin{tabular}{l|ccc|cc|c}
        \toprule
        & \multicolumn{3}{c|}{\textbf{Plan}}
        & \multicolumn{2}{c|}{\textbf{Optimization}}
        & \multirow{2}{*}{\shortstack{\textbf{Oracle}\\\textbf{cost}}} \\
        \cmidrule(lr){2-4}
        \cmidrule(lr){5-6}
        \textbf{Benchmark}
        & \textbf{Quality}
        & \textbf{Cost}
        & \textbf{Std}
        & \textbf{Cost}
        & \textbf{Latency}
        & \\
        \midrule
        Sustainability
        & 0.97$\times$
        & 1.60$\times$
        & 0.56$\times$
        & 1.31$\times$
        & 1.05$\times$
        & 0.39$\times$ \\

        Summary Haystack
        & 0.87$\times$
        & 0.69$\times$
        & 1.16$\times$
        & 0.87$\times$
        & 1.14$\times$
        & 0.35$\times$ \\

        \midrule
        \textbf{Average}
        & 0.92$\times$
        & 1.05$\times$
        & 0.81$\times$
        & 1.07$\times$
        & 1.09$\times$
        & 0.37$\times$ \\
        \bottomrule
    \end{tabular}
\end{table}
\subsubsection{RAPTOR Optimizes Well Without Ground Truth}\label{sec:oracle}
In real workloads, query ground truth is often not available. Thus, a robust semantic query optimizer should also function well without access to ground truth. We applied the algorithm described in Section \ref{sec:oracle_ground_truth_algorithm} to cheaply generate an oracle ground truth for the optimization subset. We evaluated RAPTOR's performance using this oracle ground truth on the hardest Summary Haystack benchmark and the largest input size Sustainability benchmark. In Table~\ref{table:oracle_performance_summary}, we compare the original RAPTOR performance with this oracle ground truth-guided optimization by reporting benchmark and overall geometric means of per-query performance metric ratios relative to the original values. Using the oracle ground truth, RAPTOR reached $92\%$ of its original quality at similar optimization cost and latency. The cost to generate the oracle ground truth was also cheap, averaging $0.37\times$ the optimization search cost.

\begin{table}[t]
    \centering
    \small
    \setlength{\tabcolsep}{6pt}
    \caption{Mean, std of the fraction of relevant records captured in optimization subsets, averaged over $\mathbf{10}$ different seeds.}
    \label{table:sampling_hits_table}
    \begin{tabular}{l|ccc}
        \toprule
        \textbf{Benchmark}
        & \textbf{Baseline}
        & \textbf{Random}
        & \textbf{One-shot} \\
        \midrule
        CUAD
        & $0.36 \pm 0.00$
        & $0.29 \pm 0.12$
        & \cellcolor{lightgreen}$0.65 \pm 0.08$ \\

        SemBench
        & $0.29 \pm 0.00$
        & $0.02 \pm 0.03$
        & \cellcolor{lightgreen}$0.41 \pm 0.02$ \\

        Sustainability
        & $0.57 \pm 0.00$
        & $0.27 \pm 0.14$
        & \cellcolor{lightgreen}$0.85 \pm 0.05$ \\

        Summary Haystack
        & $0.74 \pm 0.00$
        & $0.40 \pm 0.10$
        & \cellcolor{lightgreen}$0.89 \pm 0.05$ \\

        \midrule
        \textbf{Average}
        & $0.49 \pm 0.00$
        & $0.24 \pm 0.10$
        & \cellcolor{lightgreen}$0.70 \pm 0.07$ \\
        \bottomrule
    \end{tabular}
\end{table}

\begin{figure}[!t]
    \centering
    \includegraphics[width=8.5cm]{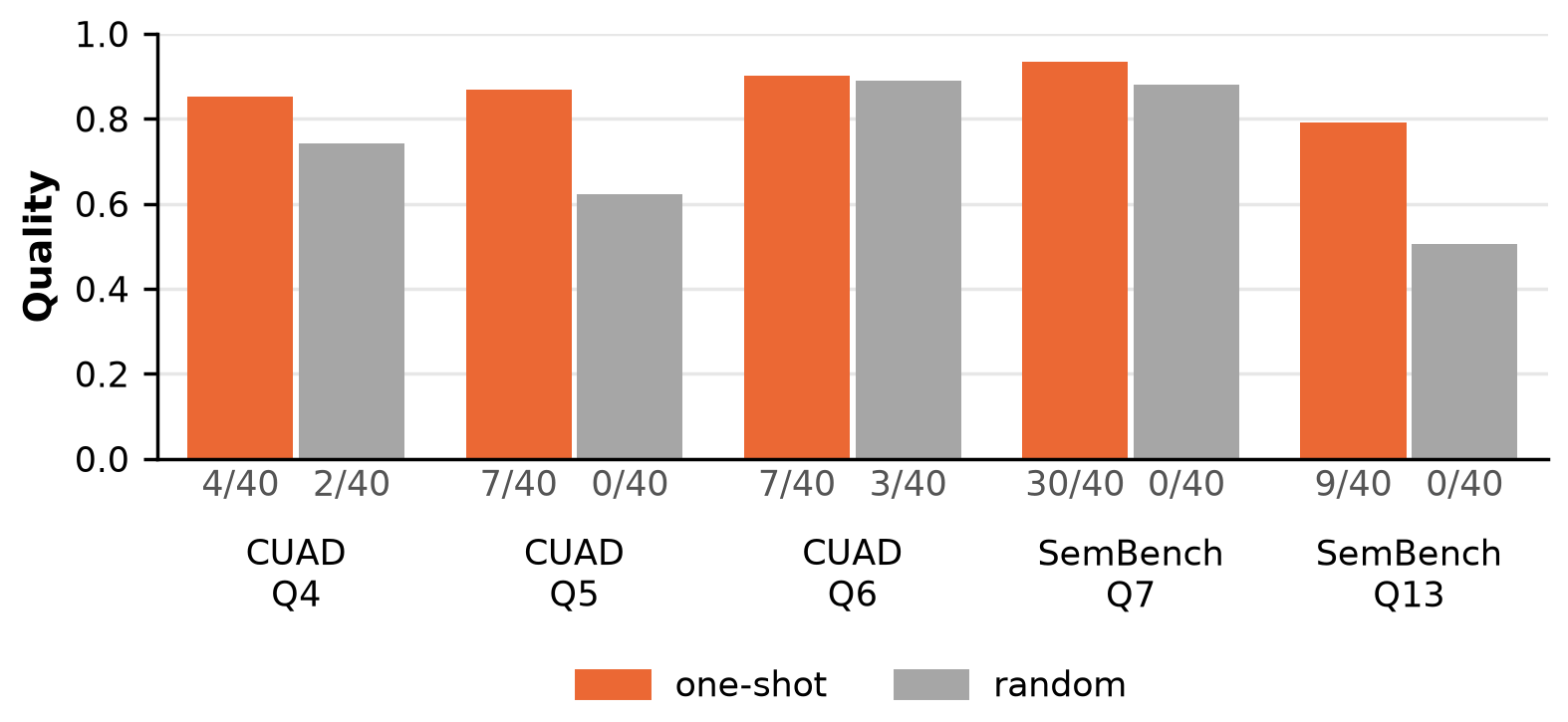}
    \caption{Quality drop from using random optimization subsets. The number of positive records in the optimization subsets is labeled under the corresponding bar.}
    \label{fig:random_subset_quality}
\end{figure}

\subsubsection{Richer Data Sampling Achieves Better Performance.}\label{sec:sampler}
We applied the one-shot sampling algorithm described in Section \ref{sec:data_sampling_algorithm} on all queries where only some of the dataset records are relevant. We compared this with random sampling and a baseline approach where we select the records with the highest embedding and BM25 similarity with the query text. 

Table~\ref{table:sampling_hits_table} shows that our one-shot algorithm consistently captured a higher fraction of the meaningful records in its optimization subset. We also ran five query case studies that have a low number of positive examples in the dataset. The quality performance is shown in Figure~\ref{fig:random_subset_quality}. When RAPTOR was run on a random subset, quality was lower, with the most significant decrease when the random subset contained no positive samples at all. Furthermore, the sampling overhead cost is negligible, averaging $0.16\%$ of optimization cost. Thus, using the simple one-shot sampling algorithm cheaply and effectively creates richer optimization subsets that enable learning from non-trivial, relevant, and challenging records. 

%% file: sections/related-work.tex
\section{Related Work}
We now discuss existing optimizers for semantic query plans and optimizers for AI systems more broadly.\\

\noindent
\textbf{Optimizing Semantic Query Systems.}
Academia and industry \cite{liskowski2025cortex, he2025bigquery, databricks2026aifunctions} have developed numerous systems for semantic query processing within the past 3 years. These systems execute queries over unstructured datasets with LLM-powered maps, filters, joins, and aggregates as well as relational operators. Many of these systems extended SQL \cite{galois2025satriani, dorbani2025flockmtl, jo2024thalamus, qi2026sema, urban2024eleet, urban2024caesura, cadenza2026ha}, while others implemented their own operator language \cite{patel2025lotus, liu2025palimpzest, shankar2024docetl}. Given the variable quality, cost, and latency of executing these semantic queries, many approaches have been proposed to optimize them, each varying greatly in the available optimizations and optimization algorithms.

Single-operator optimization approaches used cheap proxy models to offload data processing from an expensive reference algorithm \cite{patel2025lotus,zeighami2025bargain, chung2026hundredx}. Other works have extended optimization to consider both physical and logical optimizations. Abacus \cite{russo2025abacus} used a Cascades-style algorithm to greedily perform physical optimizations while also supporting operator reordering, merging, and splitting through its transformation rules. Stretto \cite{sanmartino2026stretto} separated physical and logical optimization by using gradient descent to first select the physical implementation, then dynamic programming to reorder operators. To enable joint logical and physical optimization at the plan level, MOAR \cite{wei2026moar} used Monte Carlo Tree Search with an agent to more flexibly select and write optimizations from a large set of logical and physical ``rewrites". However, in contrast to RAPTOR, these approaches rely on sample-inefficient and restrictive search algorithms. Additional optimization approaches also used task cascades \cite{shankar2026task}, approximate query processing \cite{jo2024thalamus, hou2026linearllminvocationefficient, zhang2026scaledoc, dai2024uqe, zhu2026accelerating}, result caching and materialized views \cite{zhang2026octopus, truong2026semreuse}, and KV-cache reuse \cite{liu2025optimizing, sanmartino2026stretto, son2026kalypso}.\\

\noindent
\textbf{General Multi-Operator System Optimization.}
Beyond semantic query processing, optimization has also been the focus for other AI systems. Prior work has leveraged agent-driven optimization for data preparation pipelines. AutoPrep \cite{fan2025autoprep} applied an agentic loop to plan, revise, and execute data pipelines iteratively. DeepPrep \cite{fan2026deepprep} used a tree-based agentic reasoning search to maintain a fine-grained state tree to improve global optimization. More broadly, other works have proposed composing pipelines of Language Models and agents to solve general agentic tasks such as programming \cite{zhang2025aflow, saad-falcon2025an}, question answering \cite{zhang2025aflow, hu2025automated, opsahl-ong-etal-2024-optimizing}, or multi-hop retrieval \cite{opsahl-ong-etal-2024-optimizing, yin2025autodiff}. Their optimization approaches vary in the roles of their agentic and algorithmic components. DSPy \cite{opsahl-ong-etal-2024-optimizing} and Archon \cite{saad-falcon2025an} used Bayesian optimization over agent-proposed pipelines to optimize task performance and task performance under a compute budget, respectively. AFlow \cite{zhang2025aflow} used Monte Carlo Tree Search to guide exploration and used an agent to write optimizations. LLM-AutoDiff \cite{yin2025autodiff} used agent-written critiques to back-propagate through the LLM pipelines and revise modules. ADAS \cite{hu2025automated} and OptoPrime \cite{Cheng2024TraceIT} used agents to reason over execution traces and freely propose new optimizations. In contrast to these works, RAPTOR optimizes specifically for semantic query processing and jointly optimizes for plan quality, cost, and variance.

% - agentic sql writing/optimization (TAHOE \cite{chen2026tahoetexttosqlautomatedhint}, CHASE-SQL \cite{pourreza2025chasesql}, DIN-SQL \cite{pourreza2023dinsql})

%% file: sections/conclusion.tex
\section{Conclusion}
We present RAPTOR, an agent-driven optimizer for semantic queries that efficiently optimizes plan quality, cost, and variance over a large, unrestricted search space. RAPTOR leverages frontier LLMs' reasoning capabilities by letting an agent fully drive the optimizer's search for an optimal plan. RAPTOR equips its agents with fine-grained performance signals and data exploration tools so they can efficiently navigate the search space and learn complex optimization trade-offs. We evaluate RAPTOR on a set of benchmarks with mixed domains, query tasks, and query complexities. We demonstrate that RAPTOR identifies better-performing plans than prior work with lower optimization overhead, showing the promise of agent-driven optimization for semantic queries.